\documentclass[11pt]{article}

\usepackage[margin=1.1in,letterpaper]{geometry}
\usepackage{amsmath,amssymb,amsthm,mathtools,bm}
\usepackage{xcolor,tikz}
\usepackage[authoryear,round]{natbib}
\usepackage{booktabs,array,tabularx}
\usepackage{float,placeins}
\usepackage{parskip}
\floatstyle{ruled}
\newfloat{algorithm}{tbp}{loa}
\floatname{algorithm}{Algorithm}
\usepackage{enumitem,titlesec,fancyhdr,microtype}
\usepackage{needspace}
\usepackage{hyperref}
\usepackage[capitalise]{cleveref}

\definecolor{ink}{HTML}{152C42}
\definecolor{ocean}{HTML}{1954A6}
\definecolor{teal}{HTML}{007265}
\definecolor{rust}{HTML}{A43715}
\definecolor{subtle}{HTML}{496076}

\newtheorem{theorem}{Theorem}
\newtheorem{proposition}{Proposition}

\newtheorem{lemma}{Lemma}

\theoremstyle{remark}

\newtheorem{assumption}{Assumption}

\crefname{example}{Example}{Examples}
\Crefname{example}{Example}{Examples}
\crefname{appendix}{Appendix}{Appendices}
\Crefname{appendix}{Appendix}{Appendices}

\hypersetup{
  pdftitle={Robust Conformal Selection under Fine-Label Shift},
  pdfauthor={Seungjin Choi},
  colorlinks=true,
  linkcolor=blue!70!black,
  citecolor=blue!50!black,
  urlcolor=blue!60!black
}

\providecommand{\E}{\mathbb{E}}
\newcommand{\Prb}{\mathbb P}
\newcommand{\ind}{\mathbb I}
\newcommand{\FDR}{\operatorname{FDR}}
\newcommand{\FDP}{\operatorname{FDP}}
\newcommand{\pFDR}{\operatorname{pFDR}}
\newcommand{\Kzero}{\mathcal K_0}
\newcommand{\Om}{\mathcal W}

\newcommand{\Del}{\Delta_K}
\newcommand{\calD}{\mathcal D}
\newcommand{\RCS}{\textnormal{RCS}}
\newcommand{\yield}{\operatorname{Yield}}

\newcommand{\rrob}{r_{\rm rob}}
\newcommand{\rbar}{\overline r}
\newcommand{\vhat}{\widehat{\mathcal V}}
\newcommand{\what}{\widehat{\mathcal W}}
\newcommand{\btheta}{\bm\theta}
\newcommand{\blambda}{\bm\lambda}
\newcommand{\bpi}{\bm\pi}
\newcommand{\bmu}{\bm\mu}
\newcommand{\bP}{\bm P}
\newcommand{\bw}{\bm w}
\newcommand{\bv}{\bm v}
\newcommand{\bG}{\bm\Gamma}
\newcommand{\Ncal}[1]{N_{\mathrm{cal},#1}}
\newcommand{\Bcal}[1]{B_{\mathrm{cal},#1}}
\newcommand{\Ncalvec}{\bm N_{\rm cal}}
\newcommand{\Bcalvec}{\bm B_{\rm cal}}

\titleformat{\section}{\large\bfseries\color{blue!60!black}}{{\thesection}}{1em}{}[\titlerule]
\titleformat{\subsection}{\normalsize\bfseries\color{blue!40!black}}{{\thesubsection}}{1em}{}
\titleformat{\subsubsection}{\normalsize\itshape\bfseries}{{\thesubsubsection}}{1em}{}

\begin{document}

\begin{center}
  {\LARGE\bfseries\textsf{Robust Conformal Selection under Fine-Label Shift}}\\[2em]
  {\large Seungjin Choi}\\[1em]
  {\normalsize CROID Research and aSSIST University, Korea} \\[0.5em]
\end{center}

\vspace{0.5em}
\noindent\rule{\linewidth}{1.5pt}
\vspace{0.5em}

\begin{abstract}
Conformal selection uses labeled calibration data from a source
population to identify targets among unlabeled candidates from a
test population while controlling the false discovery rate (FDR).
This guarantee can fail when the mix of non-target classes changes,
even if non-targets are equally common in both populations.
When features are grouped into cells, \emph{fine-label shift}
allows class proportions to change while cell probabilities
within each class remain fixed. Two test populations can then
have identical overall cell probabilities but different
non-target fractions in the same cell.
We propose robust conformal selection (RCS), which uses a binary
conformal score to indicate whether a candidate is proposed for
selection. Using labeled source and unlabeled test data, RCS
constructs a joint confidence region for the class-specific
importance weights. For each proposal, RCS takes the largest
weighted conformal p-value over this region and all possible
non-target labels. Since all proposals have the same score, they
receive the same p-value. All other p-values equal one, so the
Benjamini--Hochberg procedure selects all proposals or none.
We prove finite-sample FDR control for every class mixture
consistent with the test cell probabilities. The bound accounts
for the probability that the region misses the true weights.
Numerical experiments demonstrate that calibration with a point
estimate of the importance weights can fail to control FDR even
when the weights are identifiable. This occurs when a target
class and a non-target class have nearly identical cell
distributions. Under partial identification, the same point
estimate can yield FDR below the nominal level in one test
population but above it in another with identical cell
probabilities. With the same proposal rule, RCS controls FDR
in both populations by selecting in fewer batches.
\end{abstract}

\section{Introduction}
\label{sec:intro}

In many screening problems, prediction scores are readily available
for a batch of candidates, but verifying their true responses is
costly. We call candidates whose responses meet a prespecified
criterion \emph{targets} and the rest \emph{non-targets}. Our goal
is to select as many targets as possible while controlling the
false discovery rate (FDR), the expected fraction of non-targets
among the selected candidates, with the fraction defined as zero
when nothing is selected \citep{BenjaminiY95jrsssb}.

Conformalized Benjamini--Hochberg selection (cfBH) uses labeled
data from the source population to calibrate p-values for candidates
in the test population and applies the Benjamini--Hochberg (BH)
procedure. \citet{JinY2023jmlr}
establish finite-sample FDR control for cfBH under conditions
on exchangeability and the scoring rule. When non-target prevalence differs
between the source and test populations, clipped cfBH can lose
FDR control. Calibrating against source non-targets alone, as in
cfBH0, accommodates changes in prevalence provided that the score
distribution among non-targets remains fixed
\citep{JinY2023jmlr,Choi2026arxiv_nccs}.

Even when non-targets are equally common in the two populations,
their \emph{composition} can differ. Suppose a laboratory seeks
compounds whose solubility exceeds a threshold. Among non-targets,
some compounds fall far below the threshold and others just below
it (near misses). In both populations, suppose that $1\%$ of
compounds far below the threshold and $11\%$ of near misses
receive a high prediction score. If near misses account for
$20\%$ of source non-targets and $80\%$ of test non-targets,
the probabilities of a high score among non-targets are
\[
 \begin{aligned}
 \text{Source}\quad &0.80(0.01)+0.20(0.11)=0.03,\\
 \text{Test}\quad   &0.20(0.01)+0.80(0.11)=0.09.
 \end{aligned}
\]
A test non-target is three times as likely to receive a high
score. Even an arbitrarily large source calibration sample would
give cfBH0 the wrong reference distribution. In
\Cref{sec:baseline}, we show that this change alone can cause
both procedures to exceed the nominal FDR level.

The measured solubilities in the source sample allow us to
distinguish the two non-target classes. More generally, we
consider targets and non-targets that are unions of finer
response classes. We group features into cells, such as intervals
of a prediction score. Under \emph{fine-label shift}, class
proportions may change between populations while cell
probabilities within each class remain fixed. The ratio of a
class's test proportion to its source proportion is its
\emph{class-specific importance weight}.

A natural approach is to estimate these weights using black
box shift estimation (BBSE) \citep{LiptonZ2018icml} and use
them for conformal calibration \citep{PodkopaevA2021uai}.
However, the weights can be difficult to estimate when classes
have similar cell distributions. They may even be partially
identified, since different class mixtures can produce identical
test cell probabilities but different non-target fractions within
a cell \citep{TamerE2010are,Choi2026arxiv_rs}.

We propose \emph{robust conformal selection} (\RCS), which
accounts for both sources of uncertainty. We adapt the matrix
constraints of \citet{LiM2026neurips}, originally developed for
conformal prediction under label shift, to construct a joint
confidence region for the importance weights from labeled source
and unlabeled test data. We refer to these two samples as
\emph{pilot samples}. Using an independent source calibration
sample, \RCS{} calibrates a binary conformal score against the
least favorable importance weights and non-target class.
The resulting p-values lead BH to select either all candidates
proposed for selection or none.

\Needspace{6\baselineskip}
We make three contributions.
\begin{itemize}[label=$\bullet$,leftmargin=1.5em,itemsep=4pt,
                parsep=0pt,topsep=3pt]
\item \emph{Finite-sample FDR control.}
We establish FDR control for every compatible class mixture,
even when the importance weights are only partially identified.
Our guarantee accounts for uncertainty in the weight region
and dependence among conformal p-values arising from the
shared calibration sample (\Cref{thm:fdr}).

\item \emph{The effect of calibration on selection.}
We characterize when \RCS{} gives proposals a strictly smaller
p-value than class-conditional calibration \citep{GazinU2025jrssb}
and how the all-or-none rule affects FDR and target yield
(\Cref{prop:classwise,prop:precision,prop:limit}).

\item \emph{Numerical experiments.}
We demonstrate how calibration with point estimates of the
importance weights can fail under both identifiable and
partially identified mixtures. We also examine the cost of
robust calibration in terms of target yield
(\Cref{sec:cross,sec:estimated-study}).
\end{itemize}

\section{Related work}
\label{sec:related}

\textbf{Conformal selection.}
The p-values of cfBH0 \citep{JinY2023jmlr} have the same form
as those used in conformal outlier detection \citep{BatesS2023aos}.
Calibrating against non-targets alone accommodates changes in
their prevalence as long as their score distribution remains
fixed \citep{Choi2026arxiv_nccs}. A change in the mix of non-target
classes can invalidate this assumption.

\textbf{Risk control and selective classification.}
Learn then Test \citep{AngelopoulosAN2025aoas} tests whether
the population risk exceeds a prescribed bound at each setting
of a tuning parameter. Controlling the familywise error rate
limits the probability of certifying any setting that violates
the bound. In Learn-Then-Select \citep{ZhaoG2023arxiv}, the
hypotheses concern the tentative labels of individual candidates.
Under label shift, the guarantee on the expected fraction of
incorrect labels among reported predictions holds in finite
samples for a single fixed label and asymptotically for the
all-class procedure, which chooses a label for each candidate.
This error rate coincides with FDR when the fixed label is the
sole target. With several target classes, confusing one target
class with another still gives a true discovery in \RCS{}.

\textbf{Class-conditional calibration.}
To select prediction sets that exclude all non-target classes,
class-conditional InfoSP \citep{GazinU2025jrssb} applies BH to the
largest p-value over those classes. With one fixed target label,
Learn-Then-Select takes the same maximum over competing classes
\citep{ZhaoG2023arxiv}. The InfoSP guarantee assumes
distinct scores. Learn-Then-Select breaks ties at random and
allows ordinary or adaptive BH. With a binary score, all ties
counted and ordinary BH, both constructions give the same
class-conditional rule (\Cref{app:infosp}). When every class
appears in calibration, \Cref{prop:classwise} identifies this
rule with \RCS{} over the full simplex and characterizes when
restricting the weights strictly lowers the p-value.

\textbf{Label shift and partial identification.}
Changes in subclass proportions can alter the score distribution
within a broader class \citep{FormanG2006sigir,AlaizRodriguezR2011neurocomputing}.
BBSE expresses the distribution of test predictions as a mixture
of class-conditional distributions estimated from source data
\citep{LiptonZ2018icml}. Linear independence of these
distributions ensures uniqueness \citep{GargS2020neurips}.
Even with known class-conditional cell distributions and test
cell probabilities, several mixtures may be compatible. Robust
selection in this setting controls the expected false discovery
proportion conditional on the observed cells and each nonempty
selected set, uniformly over compatible mixtures
\citep{Choi2026arxiv_rs}. \RCS{} estimates the cell probabilities
from finite samples and controls FDR for each compatible mixture,
averaging over the samples and proposal draws.

\textbf{Conformal prediction under label shift.}
Weighted conformal prediction accommodates covariate shift
\citep{TibshiraniR2019neurips} and label shift
\citep{PodkopaevA2021uai}, including shifts in the distribution
of molecular properties \citep{LeeHS2025reliableML}. Conformal
Bayes can adapt the score by adjusting the posterior during
training or tilting the posterior predictive after training
\citep{Choi2026eiml}. In full conformal Bayes, the tilt can be
applied after augmenting the sample with each candidate response
\citep{KimJY2026copa}. Under continuous label shift, sensitivity
analysis can vary the score and the weights jointly over a family
of label tilts \citep{Choi2026arxiv_jtscb}. In \RCS{}, we fix
the binary scoring rule before calibration and vary the weights
over a confidence region.

\textbf{Uncertainty in the importance weights.}
Robust prediction sets can account for distribution shift through
likelihood ratio bounds \citep{JinY2023pnas} or an $f$-divergence
ball \citep{CauchoisM2024jasa}. Under label shift, \citet{SiW2024iclr}
propagate confidence intervals through Gaussian elimination to
construct PAC prediction sets. \citet{LiM2026neurips} derive
linear constraints directly from simultaneous bounds on source
and test probabilities and maximize a weighted conformal threshold
over the resulting region for each possible label. We adapt their
constraints to a rectangular table of cells and response classes
(\Cref{app:region}).

\textbf{FDR control under distribution shift.}
For a single test, \citet{BergerRL1994jasa} maximize a p-value
over a confidence set for a nuisance parameter and add an upper
bound on the probability of noncoverage. \RCS{} accounts for
noncoverage by lowering the BH level. Dependence among p-values
poses a separate problem. Under covariate shift, ordinary BH can
fail for weighted conformal p-values \citep{LimR2026arxiv}, and
weighted conformalized selection uses conditional independence
to control FDR \citep{JinY2026biometrika}. Under fine-label
shift, a candidate's weight depends on its unobserved class.
Our proof builds on the risk-adjusted e-values of
\citet{BaiT2026arxiv}, who extend e-BH \citep{WangR2022jrsssb}
to general losses. We adapt their weighted exchangeability
argument to handle both the unknown class and the shared
calibration sample (\Cref{lem:risk,thm:fdr}).

\Needspace{8\baselineskip}
\section{Problem setup and source calibration}\label{sec:setup}

\subsection{Fine-label shift and compatible mixtures}\label{sec:mixtures}

Let the \emph{cell} $C=\phi(X)\in\{1,\ldots,d\}$ index
a measurable partition of the feature space. For instance, given a
base predictor $\widehat f$ and score intervals $I_1,\ldots,I_d$, set
$\phi(x)=c$ when $\widehat f(x)\in I_c$. We use the same map $\phi$
in both populations. Throughout, we condition on any independent
training data used to fit the predictor and define the cells
(\Cref{sec:pilot-samples}). Once $\phi$ is fixed, \RCS{} uses $X$
only through $C$.

Let $Y\in\{1,\ldots,K\}$ denote the response class and let $\Kzero$
be a nonempty proper subset of classes, the non-targets. The target
indicator is $Z=\ind\{Y\notin\Kzero\}$. Write
$P$ and $Q_\lambda$ for the source and test distributions, with class
proportions $\pi_k=P(Y=k)$ and $\lambda_k=Q_\lambda(Y=k)$.

\begin{assumption}[Fine-label shift]\label{assump:fine}
Every class has positive source probability $\pi_k>0$. Let
$\Gamma_{ck}=P(C=c\mid Y=k)$ for every $c,k$. The class proportions
may change, but for each $k$ with $\lambda_k>0$,
\[
 Q_\lambda(C=c\mid Y=k)=\Gamma_{ck}\qquad(c=1,\ldots,d).
\]
\end{assumption}

Here \emph{fine} refers to the response classes $Y$ underlying the
binary label $Z$. \Cref{assump:fine} places no restriction on $d$
relative to $K$. The distribution of $C$ given $Z=0$ can still
change with the mix of non-target classes. The source joint
probabilities and test cell probabilities are
\[
 P_{ck}=P(C=c,Y=k)=\Gamma_{ck}\pi_k,\qquad
 \mu_c=Q_\lambda(C=c)=\sum_k\Gamma_{ck}\lambda_k.
\]
Let $\bP=(P_{ck})$ and $\bG=(\Gamma_{ck})$. The class-specific
importance weights $w_k=\lambda_k/\pi_k$ satisfy
$Q_\lambda(C=c,Y=k)=P_{ck}w_k$. A mixture is \emph{compatible}
if it reproduces the test cell probabilities. The sets of compatible
mixtures and unnormalized importance weights are
\begin{equation}\label{eq:compatible}
 \Lambda=\{\blambda\ge0:\bG\blambda=\bmu\},\qquad
 \Om_{\rm raw}=\{\bw\ge0:\bP\bw=\bmu\}.
\end{equation}
A mixture lies in $\Lambda$ exactly when its weights lie in $\Om_{\rm raw}$.
Summing over cells gives $\bm1^\top\blambda=1$ and
$\bpi^\top\bw=1$, respectively. The same mixture determines
the non-target probabilities in \emph{all} cells with $\mu_c>0$,
\begin{equation}\label{eq:cell-null}
 \ell_c(\blambda)=Q_\lambda(Z=0\mid C=c)
   =\frac{\sum_{k\in\Kzero}\Gamma_{ck}\lambda_k}{\mu_c}.
\end{equation}
If the $d\times K$ matrix $\bG$ has full column rank,
which requires $d\ge K$, the test cell probabilities $\bmu$
uniquely determine $\blambda$. When $d<K$, $\bG$ necessarily
has a nonzero null vector. If all class proportions are
positive, sufficiently small perturbations along this vector
preserve compatibility, so the mixture is only partially
identified. At the boundary of the probability simplex,
however, nonnegativity can rule out every such perturbation.
For example, if one class has a strictly higher probability
of a given cell than all other classes and the test probability
of that cell equals this maximum, the entire test population
must belong to that class.

Whether this ambiguity matters for selection depends on which
classes are hard to distinguish. Moving mass between two classes
with identical cell distributions leaves $\bmu$ unchanged. If the
classes have the same target status, it also leaves every $\ell_c$
unchanged. If exactly one is a target, $\ell_c$ changes in each cell
where the classes occur. In \Cref{sec:estimated-study}, all compatible
mixtures give $\mu_2=0.6502$, but $\ell_2$ ranges from $0.857$ to
$0.945$.

\subsection{Data splitting and performance measures}\label{sec:pilot-samples}

We split the labeled source data into a \emph{proper training set}
$\calD_{\rm tr}$, a source pilot sample $\calD_P$ and a source
calibration sample $\calD_{\rm cal}$. We split the unlabeled test
data into a test pilot sample $\calD_Q$ and the test batch
$\calD_{\rm test}$. Only candidates in $\calD_{\rm test}$ are
eligible for selection.

The source and test observations are independent draws from $P$
and $Q_\lambda$, respectively. We assign observations to disjoint
samples of fixed positive sizes independently of their values. We use only
$\calD_{\rm tr}$ to fit $\widehat f$ and choose any data-dependent
cell boundaries. We then apply the same fixed map $\phi$ to the
other four samples. If $\phi$ is specified in advance, we can omit
the training set.

\begin{table}[!htbp]
\centering\small
\caption{Data splitting for \RCS{}. After training, we record the
cell $C=\phi(X)$ for each observation. The two test samples have
no observed response labels.}
\label{tab:samples}
\begin{tabularx}{\linewidth}{@{}ll>{\raggedright\arraybackslash}X@{}}
\toprule
Sample & Observations & Role\\
\midrule
Proper training set
& $\calD_{\rm tr}=\{(X_i^{\rm tr},Y_i^{\rm tr})\}_{i=1}^{n_{\rm tr}}$
& Fit the base predictor and fix the cells.\\
\addlinespace
Source pilot sample
& $\calD_P=\{(C_i^P,Y_i^P)\}_{i=1}^{n_P}$
& Estimate $P_{ck}$ and, if needed, learn the proposal rule.\\
\addlinespace
Test pilot sample
& $\calD_Q=\{C_i^Q\}_{i=1}^{n_Q}$
& Estimate the test cell probabilities $\mu_c$.\\
\addlinespace
Source calibration sample
& $\calD_{\rm cal}=\{(\widetilde C_i,\widetilde Y_i)\}_{i=1}^n$
& Compute the robust conformal ratio.\\
\addlinespace
Test batch
& $\calD_{\rm test}=\{C_j\}_{j=1}^m$
& Propose candidates and apply BH.\\
\bottomrule
\end{tabularx}
\end{table}

Conditional on training, the remaining four samples in
\Cref{tab:samples} are mutually independent, with i.i.d.\ observations
within each. Write $\calD=(\calD_P,\calD_Q)$ for the two pilot samples.
We use $\calD$ to construct the region $\what$ for the normalized
importance weights. The rule $\btheta=(\theta_1,\ldots,\theta_d)^\top
\in[0,1]^d$ is prespecified or a function of $\calD$ alone.
Given $\calD$ and the cells, we independently propose
each calibration observation and each test candidate in cell $c$
with probability $\theta_c$. Write $\widetilde A_i$ and $A_j$ for
the respective indicators. In the test batch, let $S_{\rm prop}=\{j:A_j=1\}$
be the proposed set and $R_{\rm prop}=|S_{\rm prop}|$ the number of proposals.

For a selected set $S$, write $R=|S|$, $V=\sum_{j\in S}(1-Z_j)$
and $T=R-V$ for the numbers of selections, false discoveries and
true discoveries. With $x\vee y=\max\{x,y\}$, the false discovery
proportion $\FDP=V/(R\vee1)$ is zero when nothing is selected.
The test cells have the same distribution under every compatible
mixture. We therefore require
\begin{equation}\label{eq:fdr-criterion}
 \FDR_\lambda=\E_\lambda[\FDP]\le\alpha
 \quad\text{for every }\blambda\in\Lambda.
\end{equation}
With the trained predictor and cells fixed, the expectation averages
over both pilot samples, the calibration sample, the test batch and
the proposal draws.
The guarantee need not hold conditional on the realized calibration
sample or the selected set.

We also report \emph{activity} $\operatorname{Act}=\Prb_\lambda(R>0)$ and
\emph{yield} $\yield_\lambda=\E_\lambda[T]/m$, the expected number of
true discoveries per candidate. Activity is common to all compatible
mixtures because \RCS{} uses only the source data, the test cells
and independent random draws. When $\operatorname{Act}>0$, the positive
FDR of \citet{StoreyJD2003aos} and its relation to the FDR are
\[
 \pFDR_\lambda=\E_\lambda[\FDP\mid R>0],\qquad
 \FDR_\lambda=\operatorname{Act}\cdot\pFDR_\lambda .
\]
Selecting in one batch out of four with pFDR $0.20$ gives the same
FDR as selecting in every batch with pFDR $0.05$, but the expected
fraction of non-targets among nonempty selections is four times as
large.

\subsection{Why source calibration can fail at unchanged prevalence}
\label{sec:baseline}

Let higher values of a fixed score $g(C)$ indicate more promising
candidates. Write $N_0$ for the number of source calibration
non-targets and $H_j$ for the number of these whose scores are
at least $g(C_j)$, including all ties. We use the deterministic
versions of clipped cfBH and cfBH0 that count every tie
\citep{JinY2023jmlr,Choi2026arxiv_nccs}. They apply BH at level
$\alpha$ to
\begin{equation}\label{eq:baselines}
 p_j^{\rm clip}=\frac{1+H_j}{n+1},\qquad
 p_j^{\rm null}=\frac{1+H_j}{N_0+1},
\end{equation}
respectively. As $n\to\infty$, at score $u$ these converge to
$P(Z=0,g(C)\ge u)$ and $P(g(C)\ge u\mid Z=0)$.
Changing the denominator removes the source prevalence factor.
Both numerators still reflect the source mix of non-target classes.

The example of \Cref{sec:intro} has two cells, high and low scores,
with $\bpi=(0.4,0.1,0.5)^\top$, $\blambda=(0.1,0.4,0.5)^\top$ and
high-score probabilities $\Gamma_{1k}=0.01$, $0.11$ and $0.90$ for
$k=1,2,3$. Both populations have non-target prevalence $0.5$, and
$\alpha=0.08$. The test probability of a high score is
$\mu_1=0.1(0.01)+0.4(0.11)+0.5(0.90)=0.495$. As $n,m\to\infty$, the
fraction of high scores in the test batch tends to $\mu_1$, so BH
compares their common p-value with $\alpha\mu_1$. In the limit,
\[
 \underbrace{0.015}_{\text{clipped cfBH}}<
 \underbrace{0.030}_{\rm cfBH0}<
 \underbrace{0.08(0.495)}_{\text{BH threshold }=0.0396}<
 \underbrace{0.045}_{Q_\lambda(Z=0,C=1)} .
\]
The last term is the test non-target mass in the high cell, which
the clipped p-value would approach if it were calibrated on the test
population. The low-score p-values tend to $0.5$ and $1$. Both
procedures therefore select exactly the high scores with probability
tending to one, giving limiting FDR $0.045/0.495=1/11>0.08$.
Weighting the two non-target classes by $w_1=1/4$ and $w_2=4$
recovers the test mass $(1/4)(0.4)(0.01)+4(0.1)(0.11)=0.045$.
The test cell probabilities alone do not identify these weights.
For example, putting all non-target mass in class $k\in\{1,2\}$
gives $\lambda_k=(0.90-\mu_1)/(0.90-\Gamma_{1k})$. These two
endpoints give high-score non-target fractions of $0.009$ and
$0.114$, respectively. In the next section we account for both the unknown weights and
the unobserved class of each candidate.

\section{Robust conformal selection}\label{sec:method}

Robust conformal selection (\RCS) proceeds in three steps
(\Cref{fig:overview} and \Cref{alg:rcs}). First, we construct a joint confidence
region for the importance weights and fix a proposal probability
for each cell. The probabilities can be prespecified or learned
from the pilot samples. Second, we use the region and an independent
source calibration sample to compute the robust conformal ratio
$\rrob$. It serves as the p-value for all proposals and determines
how many proposals BH requires for selection. Finally, we apply
the rule to the test batch. BH selects all proposals if their
number reaches this minimum and none otherwise.

\begingroup
\setlength{\intextsep}{9pt}
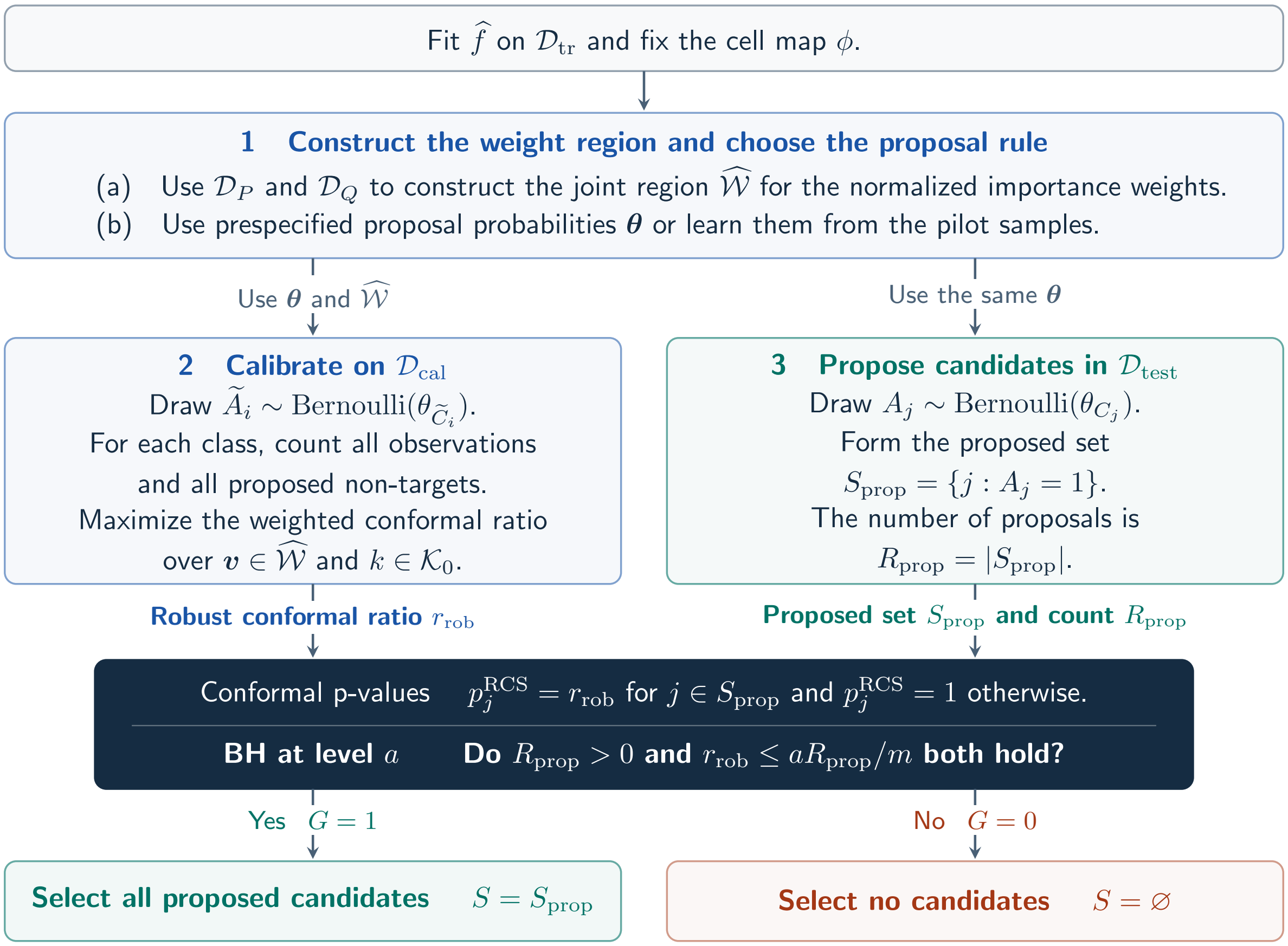
\begin{figure}[!htb]
\centering
\begin{tikzpicture}[x=1cm,y=0.91cm,
  every node/.style={font=\sffamily\small,text=ink,inner sep=0pt},
  heading/.style={font=\sffamily\bfseries\small},
  stage/.style={rounded corners=4pt,line width=.65pt},
  flow/.style={-stealth,draw=subtle,line width=.85pt},
  tag/.style={font=\sffamily\footnotesize,text=subtle,fill=white,inner sep=2pt}]
\draw[stage,draw=subtle!60,fill=subtle!4] (0,1.44) rectangle (15.6,.56);
\node at (7.8,1) {Fit $\widehat f$ on $\calD_{\rm tr}$ and fix the cell map $\phi$.};
\draw[flow] (7.8,.56) -- (7.8,.03);
\draw[stage,draw=ocean!55,fill=ocean!4] (0,0) rectangle (15.6,-1.95);
\node[heading,text=ocean] at (7.8,-.42) {1\quad Construct the weight region and choose the proposal rule};
\node[anchor=west] at (1.10,-.97) {(a)\quad Use $\calD_P$ and $\calD_Q$ to construct the joint region $\what$ for the normalized importance weights.};
\node[anchor=west] at (1.10,-1.52) {(b)\quad Use prespecified proposal probabilities $\btheta$ or learn them from the pilot samples.};

\draw[flow] (3.76,-1.95) -- (3.76,-2.99);
\draw[flow] (11.84,-1.95) -- (11.84,-2.99);
\node[tag] at (3.76,-2.43) {Use $\bm\theta$ and $\what$};
\node[tag] at (11.84,-2.43) {Use the same $\bm\theta$};

\draw[stage,draw=ocean!55,fill=ocean!4] (0,-3.02) rectangle (7.52,-6.32);
\draw[stage,draw=teal!60,fill=teal!4] (8.08,-3.02) rectangle (15.6,-6.32);
\node[heading,text=ocean] at (3.76,-3.41) {2\quad Calibrate on $\calD_{\rm cal}$};
\node at (3.76,-3.94) {Draw $\widetilde A_i\sim\operatorname{Bernoulli}(\theta_{\widetilde C_i})$.};
\node[align=center] at (3.76,-4.73)
  {For each class, count all observations\\[2pt]
   and all proposed non-targets.};
\node[align=center] at (3.76,-5.75)
  {Maximize the weighted conformal ratio\\[2pt]
   over $\bm v\in\what$ and $k\in\Kzero$.};

\node[heading,text=teal] at (11.84,-3.41) {3\quad Propose candidates in $\calD_{\rm test}$};
\node at (11.84,-3.94) {Draw $A_j\sim\operatorname{Bernoulli}(\theta_{C_j})$.};
\node[align=center] at (11.84,-4.73)
  {Form the proposed set\\[2pt]
   $S_{\rm prop}=\{j:A_j=1\}$.};
\node[align=center] at (11.84,-5.75)
  {The number of proposals is\\[2pt]
   $R_{\rm prop}=|S_{\rm prop}|$.};

\draw[flow] (3.76,-6.32) -- (3.76,-7.31);
\draw[flow] (11.84,-6.32) -- (11.84,-7.31);
\node[tag,text=ocean,font=\sffamily\bfseries\footnotesize] at (3.76,-6.77) {Robust conformal ratio $\rrob$};
\node[tag,text=teal,font=\sffamily\bfseries\footnotesize] at (11.84,-6.77) {Proposed set $S_{\rm prop}$ and count $R_{\rm prop}$};

\draw[stage,fill=ink,draw=ink] (1.1,-7.34) rectangle (14.5,-9.07);
\node[text=white] at (7.8,-7.81)
  {Conformal p-values \quad $p_j^{\rm RCS}=\rrob$ for $j\in S_{\rm prop}$ and $p_j^{\rm RCS}=1$ otherwise.};
\draw[white!32!ink,line width=.45pt] (1.55,-8.22) -- (14.05,-8.22);
\node[heading,text=white] at (7.8,-8.63)
  {BH at level $a$\qquad Do $R_{\rm prop}>0$ and $\rrob\le aR_{\rm prop}/m$ both hold?};

\draw[flow] (3.76,-9.07) -- (3.76,-10.01);
\draw[flow] (11.84,-9.07) -- (11.84,-10.01);
\node[tag,text=teal] at (3.76,-9.49) {Yes \enspace $G=1$};
\node[tag,text=rust] at (11.84,-9.49) {No \enspace $G=0$};
\draw[stage,draw=teal!60,fill=teal!5] (0,-10.04) rectangle (7.52,-11.11);
\draw[stage,draw=rust!50,fill=rust!4] (8.08,-10.04) rectangle (15.6,-11.11);
\node[heading,text=teal] at (3.76,-10.575) {Select all proposed candidates \quad $S=S_{\rm prop}$};
\node[heading,text=rust] at (11.84,-10.575) {Select no candidates \quad $S=\varnothing$};
\end{tikzpicture}
\caption{Robust conformal selection with the five samples in
\Cref{tab:samples}. Calibration fixes $\rrob$ before the test
batch arrives. The batch determines the proposals and the threshold
$aR_{\rm prop}/m$, where $a=(\alpha-\delta)/(1-\delta)$ accounts for the
probability that the region misses the true normalized importance weights.}
\label{fig:overview}
\end{figure}
\endgroup

\subsection{Step 1. Construct the weight region and choose the proposal rule}
\label{sec:pilot-fit}

Step~1 supplies two inputs to calibration. The region $\what$
describes which importance weights are plausible. The rule
$\btheta$ specifies how often to propose candidates from each
cell. Even when $\btheta$ is given, we need $\what$ to calibrate it.

\begin{samepage}
\textbf{(a) Construct the weight region.}
We adapt the matrix constraints of \citet{LiM2026neurips} to
the $d\times K$ matrix of source joint probabilities $\bP$.
For $\bw\in\Om_{\rm raw}$, define the normalized importance weights
\[
 \bv(\bw)=\frac{\bw}{\bm1^\top\bw}\in\Del,
 \qquad
 \Del=\{\bv\ge0:\bm1^\top\bv=1\}.
\]
With $\bv=\bv(\bw)$, we can write $\bP\bw=\bmu$ as
$\bP\bv=\zeta\bmu$, where $\zeta=1/(\bm1^\top\bw)=\bpi^\top\bv$.\par
\end{samepage}

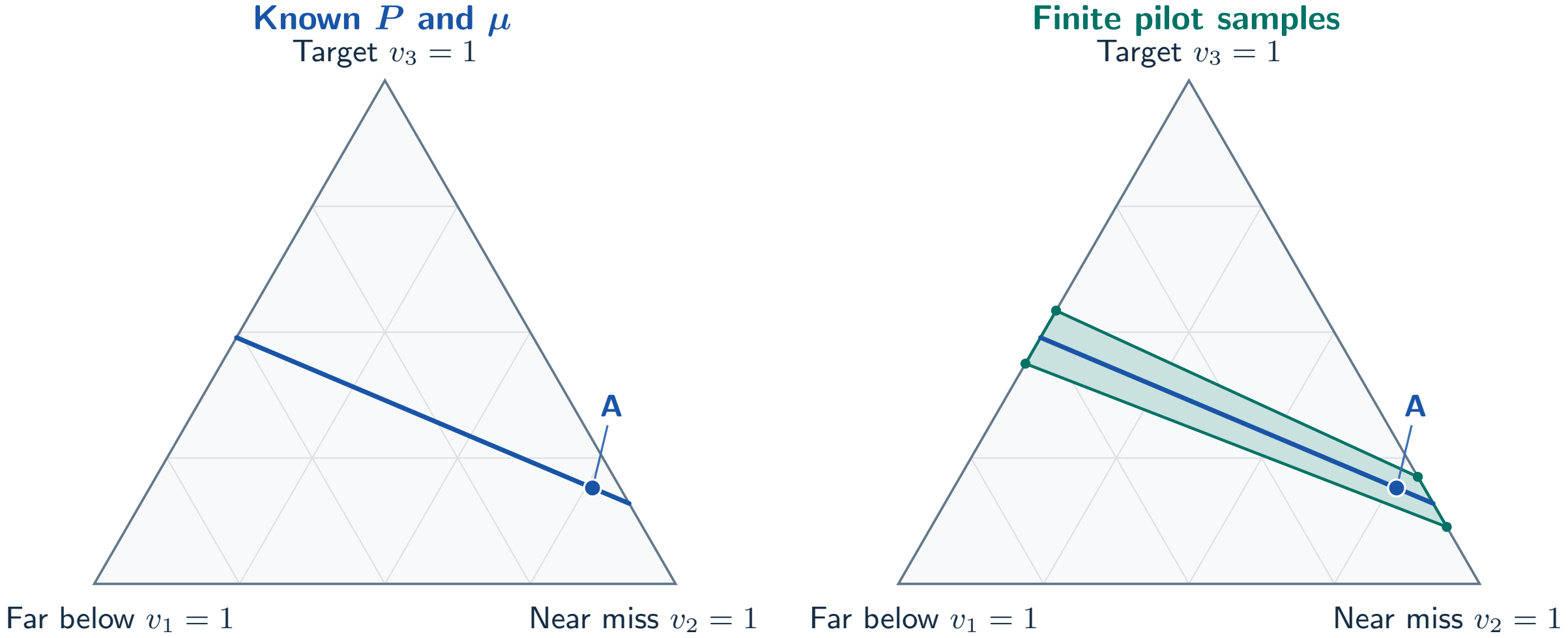
\begin{figure}[ht!]
\centering
\foreach \panel in {0,1}{%
\begin{minipage}[c]{.49\linewidth}
\centering
{\sffamily\small\bfseries
\ifnum\panel=0\relax\color{ocean}Known $\bP$ and $\bmu$%
\else\color{teal}Finite pilot samples\fi}\par
\begin{tikzpicture}[x=1cm,y=1cm,
 every node/.style={font=\sffamily\footnotesize,text=ink,inner sep=0pt},
 title/.style={font=\sffamily\small\bfseries,text=ink},
 tag/.style={font=\sffamily\footnotesize\bfseries},
 tick/.style={font=\sffamily\scriptsize,text=subtle}]
\begin{scope}[shift={(0.95,0.66)}]
 \begin{scope}[x={(5.90cm,0cm)},y={(2.95cm,5.10955cm)}]
  \coordinate (far) at (0,0);
  \coordinate (near) at (1,0);
  \coordinate (target) at (0,1);
  \coordinate (nw) at (0.000000000,0.542755757);
  \coordinate (sw) at (0.000000000,0.437436100);
  \coordinate (ne) at (0.787359392,0.212640608);
  \coordinate (se) at (0.886889077,0.113110923);
  \coordinate (exactLeft) at (0.000000000,0.489281211);
  \coordinate (exactRight) at (0.840248963,0.159751037);
  \coordinate (vA) at (0.761904762,0.190476190);
  \fill[subtle!4] (far)--(near)--(target)--cycle;
  \foreach \f in {0.25,0.5,0.75}{
    \draw[subtle!19,line width=.4pt] (\f,0)--(\f,{1-\f})
        (0,\f)--({1-\f},\f) (\f,0)--(0,\f);}
  \draw[subtle!85,line width=.7pt] (far)--(near)--(target)--cycle;
  \ifnum\panel=1\relax
  \filldraw[fill=teal!21,draw=teal,line width=.85pt]
     (nw)--(ne)--(se)--(sw)--cycle;
  \foreach \pt in {nw,ne,se,sw}
     \fill[teal] (\pt) circle (1.45pt);
  \fi
  \draw[ocean,line width=1.35pt,line cap=round] (exactLeft)--(exactRight);
 \end{scope}
\end{scope}
\node at (3.90,6.045) {Target $v_3=1$};
\node[anchor=west] at (.04,.30) {Far below $v_1=1$};
\node[anchor=east] at (7.70,.30) {Near miss $v_2=1$};

\draw[ocean!85,line width=.6pt] (vA)--(6.16,2.27);
\filldraw[fill=ocean,draw=white,line width=.6pt] (vA) circle (2.45pt);
\node[tag,text=ocean] at (6.20,2.47) {A};
\end{tikzpicture}
\end{minipage}%
\ifnum\panel=0\relax\hfill\fi}
\caption{The blue segment gives the compatible normalized importance
weights for the two cells in \Cref{sec:baseline}. Point A corresponds
to $\blambda=(0.1,0.4,0.5)^\top$. With $n_P=n_Q=5{,}000$, the
frequencies in \Cref{sec:solubility} and $\delta=0.05$, the pilot
samples give the shaded region $\what$.}
\label{fig:weight-projection}
\end{figure}

For a desired FDR level $\alpha\in(0,1)$, choose $0<\delta<\alpha$.
From the two pilot samples, we construct simultaneous Clopper--Pearson
bounds
\[
 \bP^-\le\bP\le\bP^+,\qquad
 \bmu^-\le\bmu\le\bmu^+,
\]
which hold entrywise with joint probability at least $1-\delta$
(\Cref{app:intervals}). Since $\bv$ and $\zeta$ are nonnegative,
these bounds and $\bP\bv=\zeta\bmu$ imply
\[
 \bP^-\bv\le\zeta\bmu^+,\qquad
 \bP^+\bv\ge\zeta\bmu^-.
\]
We retain $\bv\in\Del$ if both inequalities hold in every cell for
a single scale $\zeta$ consistent with the bounds on the source
class proportions. As shown in \Cref{app:matrix}, the resulting joint
confidence region $\what$ satisfies
\begin{equation}\label{eq:coverage}
 \Prb\left\{\bv(\bw)\in\what
        \ \text{for every }\bw\in\Om_{\rm raw}\right\}\ge1-\delta .
\end{equation}
With two cells and three classes, the compatible normalized
importance weights can form a line segment when $\bP$ and $\bmu$
are known. In \Cref{fig:weight-projection}, replacing the exact
equalities by the pilot bounds expands this segment into a polygon.

To account for the possibility that $\what$ misses the true
normalized importance weights, we apply BH at a reduced level
$a<\alpha$. Suppose that whenever $\what$ contains these weights,
the expected FDP conditional on the pilot samples $\calD$ is at
most $a$. We establish this property in \Cref{sec:validity}.
Since the FDP is always at most one and the probability of missing
the true weights is at most $\delta$, the law of total expectation
gives
\[
 \FDR_\lambda
 =\E_\lambda\!\left[\E_\lambda[\FDP\mid\calD]\right]
 \le (1-\delta)a+\delta .
\]
Setting this upper bound equal to $\alpha$ gives
\begin{equation}\label{eq:level}
 a=\frac{\alpha-\delta}{1-\delta}.
\end{equation}
If a supplied region covers the weights with certainty, we skip
the interval construction and use $\delta=0$ and $a=\alpha$.
If $\what$ is empty, we select nothing.

\textbf{(b) Choose the proposal rule.}
We can specify $\btheta$ in advance, for example by setting
$\theta_c=1$ for the highest-scoring cell and zero elsewhere.
We can also learn $\btheta$ from the pilot samples.

The \emph{$80\%$ rule} in \Cref{sec:experiments} sets $\theta_c=1$
if cell $c$ is nonempty in the source pilot sample and at least
$80\%$ of its observations are targets. Otherwise it sets $\theta_c=0$.

The $80\%$ cutoff is a heuristic for identifying cells with a high
target fraction in the source population. Under fine-label shift,
this fraction can be much lower in the test population.

The choice of $\btheta$ affects target yield, but \Cref{thm:fdr}
guarantees FDR control for any rule fixed in advance or chosen
from the pilot samples and used unchanged for calibration and
testing. We leave yield optimization after BH to future work
(\Cref{sec:discussion}).

\subsection{Step 2. Calibrate the proposal rule on labeled source data}
\label{sec:gate-construction}

\RCS{} uses the proposal indicator as a \emph{binary conformal score},
\begin{equation}\label{eq:proposal}
 A(C,U)=\ind\{U\le\theta_C\},\qquad U\sim\operatorname{Unif}[0,1].
\end{equation}
For each observation in $\calD_{\rm cal}$, draw $\widetilde U_i$
independently and set $\widetilde A_i=A(\widetilde C_i,\widetilde U_i)$
without using its label. The rule proposes a candidate in cell $c$
with probability $\theta_c$. Under \Cref{assump:fine}, the resulting
proposal probability within class $k$ is
$\rho_k=\sum_c\Gamma_{ck}\theta_c$ in both populations whenever
the class is present.

All proposals tie at one. For a proposed test candidate ($A_j=1$),
the comparison in \Cref{sec:baseline} reduces to
$\ind\{\widetilde A_i\ge A_j\}=\widetilde A_i$. Thus the count $H_j$ in
\eqref{eq:baselines} includes only proposed calibration non-targets.
In class $k$, let $\Ncal{k}$ count all calibration observations and
$\Bcal{k}$ the proposed non-targets,
\[
 \Ncal{k}=\sum_{i=1}^n\ind\{\widetilde Y_i=k\},\qquad
 \Bcal{k}=\ind\{k\in\Kzero\}\sum_{i=1}^n
              \ind\{\widetilde Y_i=k\}\widetilde A_i .
\]

Write $\Ncalvec$ and $\Bcalvec$ for the two count vectors.
Adding a proposal to the calibration sample as a member of
non-target class $k$ adds $w_k$ to both the weight of proposed
non-targets and the total weight. We set the ratio to one if the
total weight is zero. The weighted conformal ratio and the
\emph{robust conformal ratio} are
\begin{equation}\label{eq:ratio}
 r(\bw,k)=\frac{\Bcalvec^\top\bw+w_k}{\Ncalvec^\top\bw+w_k},
 \qquad
 \rrob=\sup_{\bv\in\what}\ \max_{k\in\Kzero}r(\bv,k).
\end{equation}
A common scale cancels in $r(\bw,k)$, which permits normalization.
For a proposal, unit weights recover the clipped cfBH p-value
in \eqref{eq:baselines}.
All proposals receive the same $\rrob$, so we compute it once before
observing the test batch. A verified upper bound in $[\rrob,1]$
also guarantees FDR control (\Cref{app:ratio}).

For comparison, we use \emph{class-conditional calibration} (CC)
as shorthand for the binary-score version of class-conditional
InfoSP \citep{GazinU2025jrssb}. CC calibrates within each non-target
class and takes the largest resulting p-value for a proposal,
\begin{equation}\label{eq:classwise}
 r_{\rm cc}=\max_{k\in\Kzero}\frac{\Bcal{k}+1}{\Ncal{k}+1}.
\end{equation}
CC assigns one to all other candidates. With one fixed target
label, the directional maximum of \citet{ZhaoG2023arxiv} also gives
\eqref{eq:classwise} if we use the binary score $A$ and count
all ties (\Cref{app:infosp}). \Cref{sec:classwise} compares
CC with \RCS{} at a common BH level.

\subsection{Step 3. Propose test candidates and apply BH}
\label{sec:test-selection}

For each candidate in $\calD_{\rm test}$, compute the binary score
$A_j=A(C_j,U_j)$ as in \eqref{eq:proposal}, using fresh independent
draws $U_j$. Let $S_{\rm prop}=\{j:A_j=1\}$ and
$R_{\rm prop}=|S_{\rm prop}|$. Apply BH at level $a$ to
\emph{all} $m$ p-values
\begin{equation}\label{eq:rcs-p}
 p_j^{\rm RCS}=
 \begin{cases}
  \rrob,& A_j=1,\\
  1,& A_j=0.
 \end{cases}
\end{equation}

\begingroup
\setlength{\intextsep}{2pt}
\setlength{\belowcaptionskip}{0pt}
\begin{figure}[H]
\centering
\begin{tikzpicture}[x=1cm,y=.91cm,
  every node/.style={font=\small,text=ink,inner sep=0pt},
  row/.style={font=\sffamily\footnotesize,anchor=east},
  group/.style={font=\sffamily\bfseries\footnotesize,fill=white,
                inner xsep=5pt}]
 \draw[ocean!65,line width=.55pt] (2.62,1.04) |- (9.04,1.19) -- (9.04,1.04);
 \draw[subtle!65,line width=.55pt] (9.28,1.04) |- (15.58,1.19) -- (15.58,1.04);
 \node[group,text=ocean] at (5.83,1.19) {Proposed candidates};
 \node[group,text=subtle] at (12.43,1.19) {Unproposed candidates};
 \fill[ocean!10] (2.62,-.29) rectangle (9.04,.29);
 \fill[subtle!9] (9.28,-.29) rectangle (15.58,.29);
 \fill[teal!6] (6.67,-.90) rectangle (9.04,.87);
 \fill[teal!18] (6.67,-.29) rectangle (9.04,.29);
 \draw[teal,line width=.9pt,rounded corners=2pt]
    (6.67,-.90) rectangle (9.04,.87);
 \node[row] at (2.36,.59) {Rank $i$};
 \node[row] at (2.36,0) {p-value $p_{(i)}$};
 \node[row] at (2.36,-.60) {BH threshold};
 \foreach \x/\rank/\pval/\cut/\tone in {
    3.27/1/{\rrob}/{a/m}/ocean,
    4.59/2/{\rrob}/{2a/m}/ocean,
    5.93/{\cdots}/{\cdots}/{\cdots}/ocean,
    10.56/{R_{\rm prop}+1}/1/{a(R_{\rm prop}+1)/m}/subtle,
    12.32/{\cdots}/{\cdots}/{\cdots}/subtle,
    13.71/{m-1}/1/{a(m-1)/m}/subtle,
    15.14/m/1/a/subtle}{
   \node at (\x,.59) {$\rank$};
   \node[text=\tone] at (\x,0) {$\pval$};
   \node at (\x,-.60) {$\cut$};
 }
 \node[text=teal] at (7.855,.59) {$R_{\rm prop}$};
 \node[text=teal] at (7.855,0) {$\rrob$};
 \node[text=teal] at (7.855,-.60) {$aR_{\rm prop}/m$};
\end{tikzpicture}
\setlength{\abovecaptionskip}{5pt}
\caption{The highlighted rank $R_{\rm prop}$ has the largest BH threshold
among the tied proposals.}
\label{fig:ordered-pvalues}
\end{figure}
\endgroup

BH selects through the largest rank $i$ with $p_{(i)}\le ai/m$, if any.
Since $1>a$, only proposals can pass. If $R_{\rm prop}>0$, it suffices
to check the last proposal (\Cref{fig:ordered-pvalues}). Thus
\begin{equation}\label{eq:gate}
 \boxed{\displaystyle
 G=\ind\{R_{\rm prop}>0,\ \rrob\le aR_{\rm prop}/m\},\qquad
 S=\{j:A_jG=1\}.}
\end{equation}
We call $G$ the \emph{conformal gate}. It opens ($G=1$) exactly when
$R_{\rm prop}\ge L=\max\{1,\lceil m\rrob/a\rceil\}$. BH then selects
all proposals. Otherwise it selects none. Step~2 fixes $L$ before
the test batch arrives.

\begin{minipage}{\linewidth}
\setlength{\parskip}{.5\baselineskip}
\textbf{How the three steps fit together.}
Fix the pilot samples. For a new test candidate, let $s$ be the
probability of a proposal and $s_0$ the probability of a proposed
non-target. Under fine-label shift, applying the same proposal
rule in both populations gives
\[
 s=Q_\lambda(A=1),\qquad
 s_0=Q_\lambda(A=1,Z=0)
    =\frac{\E_P[w_Y^\star A(1-Z)]}{\E_P[w_Y^\star]},
 \qquad w_k^\star=\lambda_k/\pi_k .
\]
For $s>0$, the non-target fraction among proposals is
$Q_\lambda(Z=0\mid A=1)=s_0/s$.

Step~1 fixes the rule that defines $A$. Step~2 calibrates the
joint event $\{A=1,Z=0\}$ for that rule.
This explains why the denominator in \eqref{eq:ratio} includes
\emph{all} observations in the augmented sample. Step~3 uses the
observed proposal fraction $R_{\rm prop}/m$ to estimate $s$.
For $R_{\rm prop}>0$, the BH condition in \eqref{eq:gate} becomes
\[
 \rrob\le a\,\frac{R_{\rm prop}}m
 \qquad\Longleftrightarrow\qquad
 \frac{\rrob}{R_{\rm prop}/m}\le a .
\]
Applying BH only to the proposals would compare $\rrob$ directly
with $a$, which can invalidate FDR control (\Cref{app:all-bh}).
With all $m$ p-values, \Cref{thm:fdr} guarantees FDR control even
though the ratio on the right need not bound $s_0/s$ in a given batch.
\end{minipage}

\begingroup
\setlength{\intextsep}{10pt}
\begin{algorithm}[ht!]
\caption{Robust conformal selection (\RCS)}\label{alg:rcs}
\normalsize
\textbf{Inputs.} $n_{\rm tr}+n_P+n$ labeled source observations,
$n_Q+m$ unlabeled test observations, non-target classes $\Kzero$,
$0\le\delta<\alpha<1$ and a proposal rule or a procedure for choosing it.
Set $a=(\alpha-\delta)/(1-\delta)$.

\smallskip
\textbf{Split and train.} Split the data randomly as in \Cref{tab:samples}.
If needed, fit $\widehat f$ and define $\phi$ using only $\calD_{\rm tr}$.
If $\phi$ is given, take $n_{\rm tr}=0$. Apply $\phi$ to the other four samples.
\begin{enumerate}[label=\arabic*.,leftmargin=1.6em,itemsep=6pt,parsep=0pt,topsep=5pt]
\item \textbf{Construct the weight region and choose the proposal rule.}
\begin{enumerate}[label=(\alph*),leftmargin=1.8em,itemsep=3pt,parsep=0pt,topsep=3pt]
\item For $\delta>0$, construct $\what$ from $\calD_P,\calD_Q$ as in
\Cref{app:region}. For $\delta=0$, use a supplied region with certain
coverage. If $\what=\varnothing$, return $\varnothing$.
\item Use the given $\btheta\in[0,1]^d$ or choose it from the pilot
samples, for example by applying the $80\%$ rule in
\Cref{sec:pilot-fit} to $\calD_P$. If $\btheta=\bm0$, return $\varnothing$.
\end{enumerate}
\item \textbf{Calibrate on $\calD_{\rm cal}$.} Independently draw
$\widetilde A_i\sim\operatorname{Bernoulli}(\theta_{\widetilde C_i})$.
Use the labels and scores to form $\Ncalvec$ and $\Bcalvec$.
Compute $\rrob$ by \eqref{eq:ratio}, setting it to one if any
denominator can vanish. The minimum number of proposals is
\[
 L=\max\{1,\lceil m\rrob/a\rceil\}.
\]
\item \textbf{Apply BH to $\calD_{\rm test}$.} Independently draw
$A_j\sim\operatorname{Bernoulli}(\theta_{C_j})$. Form
$S_{\rm prop}=\{j:A_j=1\}$ and count $R_{\rm prop}=|S_{\rm prop}|$.
Apply BH at level $a$ to all $m$ p-values in \eqref{eq:rcs-p}.
Equivalently, return
\[
 S=\begin{cases}
 S_{\rm prop},& R_{\rm prop}\ge L,\\
 \varnothing,& R_{\rm prop}<L.
 \end{cases}
\]
\end{enumerate}
\end{algorithm}
\endgroup

\subsection{An example with two cells and three classes}\label{sec:solubility}

We return to the two cells in \Cref{sec:baseline} and keep the
nominal FDR level $\alpha=0.08$. Suppose each pilot sample
contains $5{,}000$ observations, with frequencies
\[
 \widehat{\bP}=\frac{1}{5{,}000}
 \begin{pmatrix}20&55&2{,}250\\1{,}980&445&250\end{pmatrix},
 \qquad
 \widehat{\bmu}=\frac{1}{5{,}000}
 \begin{pmatrix}2{,}475\\2{,}525\end{pmatrix}.
\]
The rows of $\widehat{\bP}$ correspond to high and low scores, and
the columns to response classes 1 and 2 (non-targets) and 3
(targets). Taking $\delta=0.05$ gives the shaded region in
\Cref{fig:weight-projection}. By \eqref{eq:level}, \RCS{} applies
BH at level
\[
 a=\frac{0.08-0.05}{1-0.05}=\frac{3}{95}\simeq0.03158 .
\]

In the source pilot sample, the target fractions are
$2{,}250/2{,}325\simeq96.77\%$ in the high-score cell and
$250/2{,}675\simeq9.35\%$ in the low-score cell. The $80\%$ rule
in \Cref{sec:pilot-fit} therefore gives $\btheta=(1,0)^\top$.
We propose all high-scoring candidates and no others.

Suppose the independent calibration sample has class counts
$\Ncalvec=(398,102,500)^\top$. Of the non-targets, $4$ in class~1
and $11$ in class~2 score high, giving $\Bcalvec=(4,11,0)^\top$.
The maximum in \eqref{eq:ratio} occurs at
$\bv\simeq(0,0.88689,0.11311)^\top$ for $k=2$ (\Cref{app:fixed-example}),
so
\[
 \rrob=\frac{(11+1)v_2}{(102+1)v_2+500v_3}\simeq0.07196 .
\]
Since $\rrob>a$, \RCS{} selects nothing even if every candidate
scores high.

Suppose $49$ of $m=100$ candidates score high. The $15$ high-scoring
calibration non-targets give p-values $16/1{,}001$ for clipped cfBH
and $16/501$ for cfBH0 by \eqref{eq:baselines}. CC uses
$\max\{5/399,12/103\}=12/103$. All low-score p-values exceed
$\alpha$, so only rank $49$ matters. The BH threshold is
$49\alpha/100=0.03920$ for these three methods and
$49a/100\simeq0.01547$ for \RCS{}.

\begingroup
\setlength{\intextsep}{7pt}
\setlength{\abovecaptionskip}{3pt}
\setlength{\belowcaptionskip}{3pt}
\begin{table}[H]
\centering\small
\caption{Selection at the nominal FDR level $\alpha=0.08$ with $49$
high scores among $100$ candidates. All four procedures use the
same calibration sample and binary scores.}
\label{tab:example}
\begin{tabular*}{\linewidth}{@{\extracolsep{\fill}}lcccc@{}}
\toprule
Procedure & High-score p-value & BH level & Threshold at rank 49 & Number selected\\
\midrule
Clipped cfBH & $16/1{,}001\simeq0.01598$ & $0.08$ & $0.03920$ & 49\\
cfBH0 & $16/501\simeq0.03194$ & $0.08$ & $0.03920$ & 49\\
Class-conditional & $12/103\simeq0.11650$ & $0.08$ & $0.03920$ & 0\\
\RCS{} & $\rrob\simeq0.07196$ & $3/95$ & $0.01547$ & 0\\
\bottomrule
\end{tabular*}
\end{table}
\endgroup

Clipped cfBH and cfBH0 select all $49$ high-scoring candidates
(\Cref{tab:example}). Among high scores, the non-target fraction
rises from $75/2{,}325\simeq3.23\%$ in the source pilot sample to
$0.045/0.495=1/11\simeq9.09\%$ under the test mixture in
\Cref{sec:baseline}, exceeding the nominal FDR level of $8\%$.
CC and \RCS{} select none. Even the unadjusted BH threshold
$0.03920$ falls below $\rrob\simeq0.07196$.

With the same proposal rule and data, \Cref{app:fixed-example}
shows that at a common BH level of $4/19$, \RCS{} selects all
$49$ proposals and CC selects none.

\section{Finite-sample FDR control and the cost of the gate}\label{sec:validity}

The gate in \eqref{eq:gate} compares a single calibration ratio
with a threshold determined by the entire test batch. We study
how this dependence affects FDR and the number of targets selected.
\begin{itemize}[label=$\bullet$,leftmargin=1.5em,itemsep=3pt,parsep=0pt,topsep=3pt]
\item \Cref{thm:fdr} establishes finite-sample FDR control for
any rule specified in advance or chosen from the pilot samples.
\item \Cref{prop:classwise} characterizes when restricting the
importance weights gives \RCS{} a smaller p-value than CC.
\item \Cref{prop:precision} quantifies how often the gate opens and
how many targets it retains. \Cref{prop:limit} relates the choice
of proposal rule to the probability of selection in large batches.
\end{itemize}

\subsection{FDR control with a shared calibration sample}

All proposals share the same calibration sample, and their BH
threshold $aR_{\rm prop}/m$ depends on the number of proposals.
Bounding the probability that a given candidate is a non-target
and receives a small p-value at a fixed threshold therefore
does not suffice to justify BH.

We use the risk-adjusted e-values of \citet{BaiT2026arxiv}.
For the loss $1-Z_j$, the required property of a nonnegative
$E_j$ is $\E[E_j(1-Z_j)]\le1$. The gate suggests assigning
$1/\rrob$ to proposals and zero to other candidates. Taking the
reciprocal of a p-value need not give an e-value in general.

\citet{BaiT2026arxiv} use weighted exchangeability under covariate
shift with known importance weights. Here a candidate's weight
depends on its unobserved response class, and the pilot samples
may leave several mixtures plausible. We show that maximizing
over both the non-target class and the normalized importance
weights in \eqref{eq:ratio} gives the required bound whenever the
region contains the true weights.

\begin{lemma}[Risk-adjusted e-values under fine-label shift]\label{lem:risk}
Under \Cref{assump:fine} and the sampling design of
\Cref{sec:pilot-samples}, let $\what$ and $\btheta$ be functions
of $\calD$, possibly constant. Fix $\blambda\in\Lambda$ and write
$w_k^\star=\lambda_k/\pi_k$. For each test candidate, define
\begin{equation*}
 E_j=
 \begin{cases}
  1/\rrob,& A_j=1,\\
  0,& A_j=0,
 \end{cases}
 \qquad\text{with }1/0=+\infty\text{ and }0\cdot\infty=0.
\end{equation*}
If Step~1 stops, set $E_j=0$ and $p_j^{\rm RCS}=1$ for all $j$.
Then, almost surely on
$\{\bv(\bw^\star)\in\what\}$,
\begin{equation}\label{eq:risk}
 \E_\lambda[E_j(1-Z_j)\mid\calD]\le1,
 \qquad j=1,\ldots,m.
\end{equation}
\end{lemma}

\begin{proof}
See \Cref{app:proof-risk}.
\end{proof}

\begin{theorem}[Finite-sample FDR control]\label{thm:fdr}
Under \Cref{assump:fine} and the sampling design of
\Cref{sec:pilot-samples}, let $\what$ and $\btheta$ each be specified
in advance or chosen from $\calD$. For every $\blambda\in\Lambda$
and fixed BH level $a\in(0,1)$, \RCS{} satisfies
\begin{equation}\label{eq:conditional-fdr}
 \E_\lambda[\FDP\mid\calD]\le a
 \qquad\text{almost surely on }
 \{\bv(\bw^\star)\in\what\}.
\end{equation}
If \eqref{eq:coverage} holds and $a=(\alpha-\delta)/(1-\delta)$
with $0\le\delta<\alpha<1$, then
\begin{equation*}
 \boxed{\displaystyle
 \sup_{\blambda\in\Lambda}\FDR_\lambda
 \le (1-\delta)a+\delta=\alpha.}
\end{equation*}
\end{theorem}

\begin{proof}
Fix $\blambda$ and condition on pilot samples $\calD$ for which
$\bv(\bw^\star)\in\what$. Let $V_{\rm prop}=\sum_{j=1}^m A_j(1-Z_j)$
count proposed non-targets. When the gate opens, $R_{\rm prop}>0$
and $\rrob\le aR_{\rm prop}/m$. Hence each proposal satisfies
$1/R_{\rm prop}\le aE_j/m$. Summing over proposed non-targets gives
\[
 \FDP=\frac{V_{\rm prop}}{R_{\rm prop}}
 \le \frac{a}{m}\sum_{j=1}^m E_j(1-Z_j).
\]
The inequality also holds when nothing is selected, since then
$\FDP=0$. This is the e-BH bound of \citet{WangR2022jrsssb}
and \citet{BaiT2026arxiv} specialized to our binary rule.
Taking conditional expectations and applying \Cref{lem:risk}
gives \eqref{eq:conditional-fdr} without any independence
assumption on the $E_j$.

Under \eqref{eq:coverage}, the probability $\varepsilon_\lambda$
that the region misses $\bv(\bw^\star)$ is at most $\delta$.
Using $\FDP\le1$ on a miss and averaging over the pilot samples gives
$\FDR_\lambda\le(1-\varepsilon_\lambda)a+\varepsilon_\lambda
\le(1-\delta)a+\delta=\alpha$ for every $\blambda\in\Lambda$.
\end{proof}

The proof also applies to a verified upper bound
$\rbar\in[\rrob,1]$ computed before observing the test batch.
Substituting $\rbar$ for $\rrob$ can only decrease the $E_j$.

A separate consequence of \Cref{lem:risk} is the generalized
p-value property of \citet{JinY2023jmlr}. We call this
\emph{joint validity} because it bounds the probability that
candidate $j$ is a non-target \emph{and} receives a small p-value.
On the coverage event in \eqref{eq:conditional-fdr}, Markov's
inequality applied to $E_j(1-Z_j)$ gives
\[
 \Prb_\lambda(Z_j=0,\ p_j^{\rm RCS}\le u\mid\calD)\le u,
 \qquad 0<u<1 .
\]
The bound extends to $u=0$ by continuity from above and is immediate
at $u=1$. Under \eqref{eq:coverage}, averaging over the pilot samples
gives the unconditional bound $(1-\delta)u+\delta$.

\subsection{Comparison with class-conditional calibration}
\label{sec:classwise}

A single non-target class can determine $r_{\rm cc}$ even if
it is rare in the test population. The test cell frequencies
can limit how much weight \RCS{} assigns to that class
(\Cref{fig:calibration-comparison}).

For nonempty $\mathcal U\subseteq\Del$, let
$\rrob(\mathcal U)=\sup_{\bv\in\mathcal U}\max_{k\in\Kzero}r(\bv,k)$.
Taking $\mathcal U=\what$ gives \RCS{}. Write $\bm e_k$ for
the vertex of $\Del$ that puts all weight on class $k$ and
$\mathcal K_{\max}$ for the set of classes attaining the
maximum in \eqref{eq:classwise}.

\begingroup
\setlength{\intextsep}{6pt}
\begin{figure}[ht!]
\centering
\begin{tikzpicture}[x=1cm,y=1cm,
  every node/.style={font=\sffamily\small,text=ink,inner sep=0pt},
  heading/.style={font=\sffamily\bfseries\small},
  panel/.style={rounded corners=4pt,line width=.65pt},
  flow/.style={-stealth,line width=.85pt,rounded corners=3pt}]
\node[heading] at (7.8,0)
 {For each possible non-target label $k\in\Kzero$, add the proposal to class $k$.};
\draw[panel,draw=subtle!60,fill=subtle!4] (0,-.45) rectangle (7.52,-1.97);
\draw[panel,draw=subtle!60,fill=subtle!4] (8.08,-.45) rectangle (15.6,-1.97);
\node[heading] at (3.76,-.87) {Each other class $\ell\ne k$};
\node[heading] at (11.84,-.87) {Class $k$};
\node at (3.76,-1.50) {$\Bcal{\ell}\qquad\Ncal{\ell}$};
\node at (11.84,-1.50) {$\Bcal{k}+1\qquad\Ncal{k}+1$};
\draw[flow,draw=ocean] (2.16,-1.97) -- (2.16,-2.97);
\draw[flow,draw=ocean] (9.91,-1.97) -- (9.91,-2.47) -- (5.36,-2.47) -- (5.36,-2.97);
\draw[flow,draw=teal] (11.84,-1.97) -- (11.84,-2.97);
\draw[panel,draw=ocean!55,fill=ocean!4] (0,-3) rectangle (7.52,-6.44);
\draw[panel,draw=teal!60,fill=teal!4] (8.08,-3) rectangle (15.6,-6.44);
\node[heading,text=ocean] at (3.76,-3.45) {Robust conformal selection (RCS)};
\node[heading,text=teal] at (11.84,-3.45) {Class-conditional calibration (CC)};
\node at (3.76,-4.04) {Weight and pool the counts across classes.};
\node at (11.84,-4.04) {Use only the counts in class $k$.};
\node at (3.76,-4.97)
 {$\displaystyle\frac{\Bcalvec^\top\bv+v_k}{\Ncalvec^\top\bv+v_k}$};
\node at (11.84,-4.97)
 {$\displaystyle\frac{\Bcal{k}+1}{\Ncal{k}+1}$};
\node at (3.76,-5.98) {Maximize over $k\in\Kzero$ and $\bv\in\what$.};
\node at (11.84,-5.98) {Maximize over $k\in\Kzero$.};
\draw[flow,draw=ocean] (3.76,-6.44) -- (3.76,-7.40);
\draw[flow,draw=teal] (11.84,-6.44) -- (11.84,-7.40);
\node[anchor=west,text=ocean] at (3.96,-6.88) {$\rrob$};
\node[anchor=west,text=teal] at (12.04,-6.88) {$r_{\rm cc}$};
\draw[panel,draw=ink,fill=ink] (0,-7.43) rectangle (15.6,-8.83);
\node[text=white] at (7.8,-7.85)
 {For each method, assign its p-value to every proposal and $1$ to all other candidates.};
\node[heading,text=white] at (7.8,-8.4) {Apply BH to all $m$ p-values.};
\end{tikzpicture}
\setlength{\abovecaptionskip}{5pt}
\caption{For a given non-target label $k$, CC uses only class $k$.
\RCS{} pools the weighted counts across all classes and includes
targets in the denominator.}
\label{fig:calibration-comparison}
\end{figure}
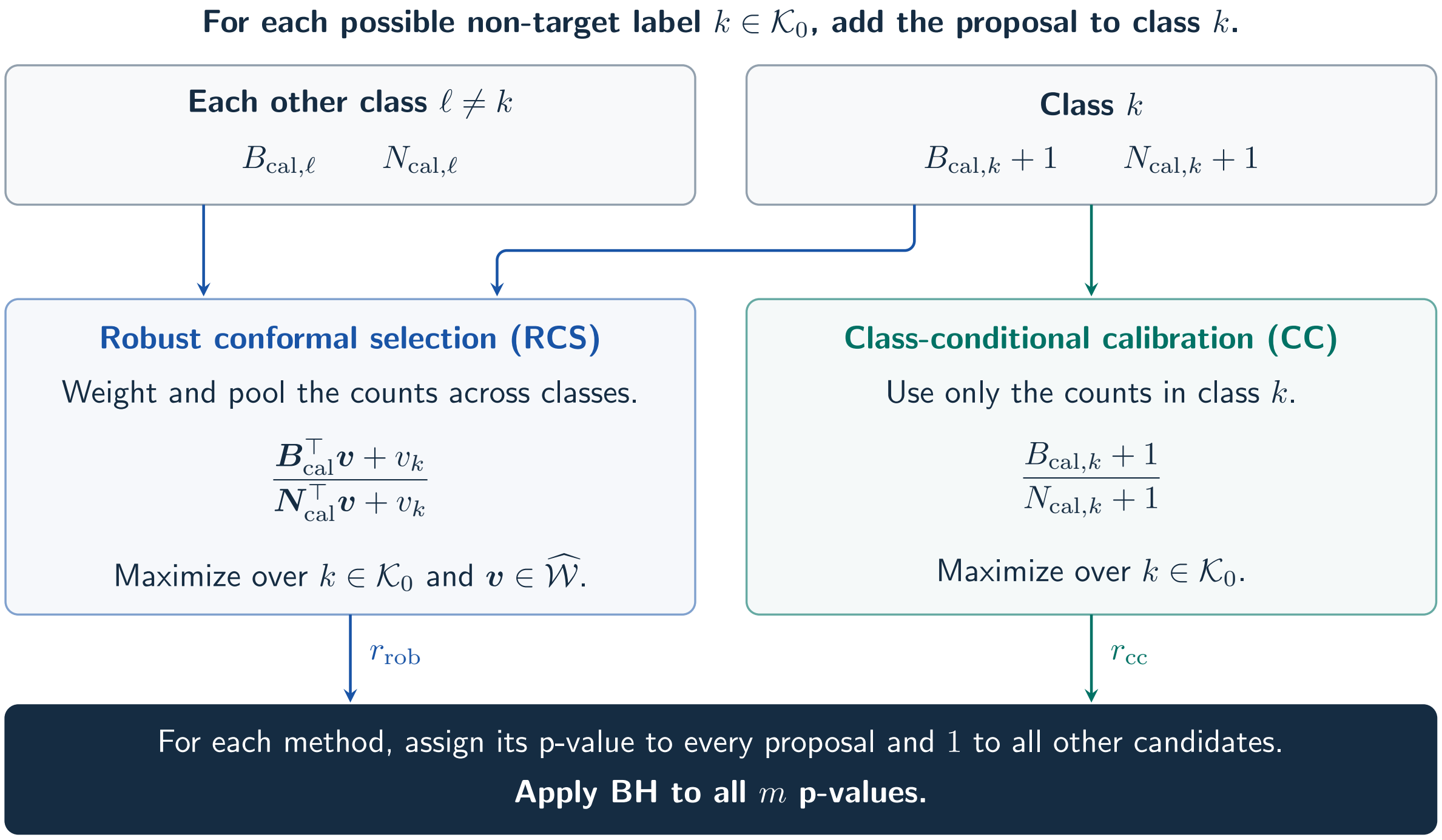
\endgroup

\begin{proposition}[Class-conditional calibration and the weight region]\label{prop:classwise}
Under \Cref{assump:fine} and the sampling design of
\Cref{sec:pilot-samples}, let the rule be fixed in advance or
chosen from the pilot samples. For every test mixture, CC at
level $0<a<1$ controls FDR at $a$ without a weight region.

Suppose every class appears in calibration. Then
\begin{equation}\label{eq:simplex}
 \rrob(\mathcal U)\le\rrob(\Del)=r_{\rm cc}
 \qquad\text{for every nonempty }\mathcal U\subseteq\Del .
\end{equation}
Thus exact \RCS{} with nonempty $\what$ retains every CC selection
on the same calibration sample and proposal draws at the same BH level.
Let the equality set $\mathcal E_{\rm cc}$ consist of the vertices
$\{\bm e_k:k\in\mathcal K_{\max}\}$ if $r_{\rm cc}<1$ and of
their convex hull if $r_{\rm cc}=1$. For any such $\mathcal U$
with closure $\overline{\mathcal U}$,
\[
 \rrob(\mathcal U)<r_{\rm cc}
 \quad\Longleftrightarrow\quad
 \overline{\mathcal U}\cap\mathcal E_{\rm cc}=\varnothing .
\]
\end{proposition}

\begin{proof}
See \Cref{app:proof-classwise}.
\end{proof}

The pilot region $\what$ is compact because it is the projection
of the polytope in \eqref{eq:pilotregion}. A strict decrease in
the p-value need not change the integer cutoff $L$.

The containment guarantee uses a common BH level. It need not hold
if CC uses $\alpha$ and \RCS{} uses $a<\alpha$. At a common level,
a verified upper bound preserves containment if it is at most
$r_{\rm cc}$ (\Cref{app:numerics}).

\subsection{How the gate affects FDR and target yield}\label{sec:precision}

A gate that opens less often can reduce FDR simply because an
empty selection has zero FDP. We hold the proposal rule fixed to
separate this effect from any change in the non-target fraction
among nonempty selections.

Fix the pilot samples $\calD$ and a compatible mixture
$\blambda$. Recall from \Cref{sec:test-selection} that the
probabilities of a proposal and a proposed non-target are
\[
 s=\sum_c\mu_c\theta_c,\qquad
 s_0=s_0(\blambda)=\sum_c\theta_c\sum_{k\in\Kzero}\Gamma_{ck}\lambda_k
     =\sum_{k\in\Kzero}\lambda_k\rho_k .
\]
For $s>0$, a proposal is a non-target with probability $s_0/s$.

If we select every proposal, the pFDR is $s_0/s$ by
\citet{StoreyJD2003aos}. A related result in \citet{Choi2026arxiv_rs}
considers a rule that selects all candidates in a fixed
collection of cells or none, depending on how many such
candidates appear in the batch.

We extend this analysis to randomized proposals and a
cutoff determined by an independent calibration sample.
In \RCS{}, the cutoff $L=\max\{1,\lceil m\rrob/a\rceil\}$
can remain random after we fix the pilot samples. For the
calculations below, set $L=m+1$ if Step~1 stops. This gives
zero activity for any proposal rule.

Write $\operatorname{Act}(\calD)$, $\FDR_\lambda(\calD)$,
$\pFDR_\lambda(\calD)$ and $\yield_\lambda(\calD)$ for
the performance measures in \Cref{sec:pilot-samples}
conditional on the pilot samples $\calD$.

\begin{proposition}[Activity, FDR and yield]\label[proposition]{prop:precision}
Suppose $s>0$. Given $\calD$, let the positive integer cutoff
$L$ be independent of $(C_j,Y_j,U_j)_{j=1}^m$. Let
$B_i\mid\calD\sim\operatorname{Bin}(i,s)$ with $B_i$ independent
of $L$ given $\calD$. The gate $\ind\{R_{\rm prop}\ge L\}$ satisfies
\begin{equation}\label{eq:tails}
\begin{aligned}
 \operatorname{Act}(\calD)&=\Prb(B_m\ge L\mid\calD),\qquad
 \FDR_\lambda(\calD)=\frac{s_0}{s}\operatorname{Act}(\calD),\\
 \yield_\lambda(\calD)&=(s-s_0)\Prb(B_{m-1}\ge L-1\mid\calD).
\end{aligned}
\end{equation}
Whenever $\operatorname{Act}(\calD)>0$, $\pFDR_\lambda(\calD)=s_0/s$. Moreover,
$(s-s_0)\operatorname{Act}(\calD)\le\yield_\lambda(\calD)\le s-s_0$.
For the \RCS{} cutoff, activity is common to all compatible mixtures.
\end{proposition}

\begin{proof}
See \Cref{app:proof-precision}.
\end{proof}

\Cref{prop:precision} shows that, for a fixed rule, raising the
cutoff can lower FDR only by selecting in fewer batches. The gate
favors batches with more proposals, so it retains at least a fraction
$\operatorname{Act}(\calD)$ of the target yield from selecting every proposal.

For a prespecified rule, $s_0/s$ is the same across pilot samples.
If we learn the rule from the pilot samples, $s_0/s$ can vary.
Conditioning on a nonempty selection gives more weight to rules
whose gates open more often. When overall activity is positive,
\[
 \pFDR_\lambda
 =\frac{\E_\lambda[\operatorname{Act}(\calD)\,s_0/s]}
        {\E_\lambda[\operatorname{Act}(\calD)]},
\]
where the product in the numerator is zero if $\operatorname{Act}(\calD)=0$.
If $s_0/s$ varies, two gates can have different overall pFDRs
even if they use the same proposals for each $\calD$.

\subsection{Proposal design and the frequency of selection}\label{sec:proposal-activity}

Proposing more candidates can increase the number of proposed
targets but lower the probability of selecting them. For $s>0$, let
$s_0^{\max}=\max_{\blambda\in\Lambda}s_0(\blambda)$.
All compatible mixtures give the same proposal probability $s$
and the same activity. When the region covers the normalized
weights of every compatible mixture, \Cref{thm:fdr} and \Cref{prop:precision}
give, almost surely,
\[
 \max_{\blambda\in\Lambda}\FDR_\lambda(\calD)
 =\frac{s_0^{\max}}{s}\,\operatorname{Act}(\calD)\le a.
\]
Since $s_0(\blambda)$ is linear, it suffices to apply the conditional
bound at the finitely many vertices of $\Lambda$. If the worst-case
fraction among proposals is $0.25$ and $a=0.10$, for instance, the
gate can open in at most $40\%$ of batches.

\begin{proposition}[Gate activity with a known weight region]\label{prop:limit}
Under \Cref{assump:fine} and the sampling design of
\Cref{sec:pilot-samples}, fix a proposal rule with $s>0$.
Let $\what=\{\bv(\bw):\bw\in\Om_{\rm raw}\}$ and use the exact ratio
$\rrob$ at $a=\alpha$. As $n,m\to\infty$,
\[
 \rrob\longrightarrow s_0^{\max},\qquad
 \alpha R_{\rm prop}/m\longrightarrow\alpha s
 \quad\text{almost surely},\qquad
 \Prb(G=1)\longrightarrow
 \begin{cases}
  1,&s_0^{\max}<\alpha s,\\
  0,&s_0^{\max}>\alpha s.
 \end{cases}
\]
\end{proposition}

\begin{proof}
See \Cref{app:proof-limit}.
\end{proof}

With the exact weight region, increasing the proposal probability
in a low-scoring cell can drive the worst-case non-target fraction
$s_0^{\max}/s$ above $\alpha$ (\Cref{app:limit-example}). In that case
the yield tends to zero, even for mixtures with $s_0/s<\alpha$.
If $s_0^{\max}/s<\alpha$, the worst-case yield tends to
$s-s_0^{\max}$ by \Cref{prop:precision}. At equality, the two limits
alone do not determine activity (\Cref{app:proof-limit}).

\section{Numerical experiments}\label{sec:experiments}

Different test mixtures can give nearly identical cell probabilities
(\Cref{sec:cross}) or exactly the same ones (\Cref{sec:estimated-study}).
In both experiments we compare the $80\%$ rule in \Cref{sec:pilot-fit}
with fixed proposal rules. For each rule, all methods share the same
proposals and calibration sample.

Classes 1 and 2 are non-targets and classes 3 and 4 are targets.
Unless otherwise stated, $n_P=n_Q=n=32{,}000$. We set $\alpha=0.20$
and $\delta=0.005$, so \RCS{} applies BH at $a=39/199\simeq0.196$. We report FDR,
activity (the probability of any selection) and yield (expected
targets selected per candidate). \Cref{app:simulation-details}
gives the simulation details.

\subsection{Identifiable but poorly separated classes}\label{sec:cross}

The rows of $\bG$ represent a high-score cell H, a middle cell M
and two low-score cells. Take
\[
 \bG=\begin{pmatrix}
 0.30&0&0.95&0\\
 0&0.950&0&0.951\\
 0.68&0&0.05&0\\
 0.02&0.050&0&0.049
 \end{pmatrix},\qquad
 \bpi=\begin{pmatrix}0.30\\0.02\\0.60\\0.08\end{pmatrix},\qquad
 \blambda=\begin{pmatrix}0.15\\0.50\\0.33\\0.02\end{pmatrix}.
\]
Since $\bG$ is invertible, $\bmu$ uniquely determines $\blambda$.
However, non-target class 2 and target class 4 fall in M with
probabilities $0.950$ and $0.951$. Swapping $\lambda_2$ and
$\lambda_4$ would reduce the non-target fraction in H and M
combined from $61.0\%$ to $7.5\%$ but change the expected count
for M by only 15 in the test pilot sample (standard deviation 89).

We deliberately chose the source proportions so that the target
fraction in M ($0.07608/0.09508\simeq80.02\%$) lies just above the
$80\%$ cutoff. Small changes in the source pilot sample can then
determine whether the rule includes M. In the test population,
the target fraction in M falls to $0.01902/0.49402\simeq3.85\%$.

The rule chose H alone in $7{,}845$ of $16{,}000$ replications
and both H and M in the other $8{,}155$. Including M adds, on
average, 95 non-targets and only 3.8 targets per batch of 200.

This raises the non-target fraction among proposals almost fivefold,
\[
 \frac{s_0}{s}=
 \begin{cases}
 0.045/0.3585\simeq0.1255,&\text{H alone},\\
 0.520/0.85252\simeq0.6100,&\text{H and M}.
 \end{cases}
\]

Plug-in calibration maximizes \eqref{eq:ratio} over non-target
labels at one estimated weight vector. We use clipped BBSE
\citep{LiptonZ2018icml} and nonnegative least squares (NNLS),
\[
 \bw^{\rm BBSE}=[\widehat{\bP}^{-1}\widehat{\bmu}]_+,\qquad
 \bw^{\rm NNLS}\in\arg\min_{\bw\ge0}
 \|\widehat{\bP}\bw-\widehat{\bmu}\|_2^2 .
\]
With $\widehat\pi_k=\sum_c\widehat P_{ck}$, we rescale each fit
to $\widehat{\bpi}^\top\widehat{\bw}=1$ and set
$\widehat\lambda_k=\widehat\pi_k\widehat w_k$. CC and both plug-in
methods use BH at $\alpha$. BBSE selects nothing if $\widehat{\bP}$
is singular.

\begin{table}[!htb]
\centering\small
\caption{Calibration of the $80\%$ rule for batches of $m=200$.
The last two columns give activity conditional on the cells
chosen by the rule. Parentheses give Monte Carlo standard errors.
Bold entries exceed $\alpha=0.20$.}
\label{tab:four}
\setlength{\tabcolsep}{3pt}
\begin{tabular*}{\linewidth}{@{\extracolsep{\fill}}lrrrrrr@{}}
\toprule
 &\multicolumn{4}{c}{Overall}&\multicolumn{2}{c}{Conditional activity}\\
\cmidrule(lr){2-5}\cmidrule(l){6-7}
Method & FDR (SE) & Activity & Yield (SE) & Targets/batch & H alone & H and M\\
\midrule
\multicolumn{7}{@{}l}{\emph{One target class and one non-target class have similar cell probabilities} ($16{,}000$ replications)}\\
CC & 0 & 0 & 0 & 0 & 0 & 0\\
BBSE & \textbf{0.2243} (0.0019) & 0.7571 & 0.2425 (0.0011) & 48.49 & $>0.9999$ & 0.5235\\
NNLS & \textbf{0.2244} (0.0019) & 0.7572 & 0.2425 (0.0011) & 48.50 & 0.9999 & 0.5237\\
\RCS{} & 0.0592 (0.0005) & 0.4715 & 0.1489 (0.0012) & 29.79 & 0.9616 & 0\\
\midrule
\multicolumn{7}{@{}l}{\emph{Both similar classes are targets} ($10{,}000$ replications, \Cref{app:nnls})}\\
CC & 0 & 0 & 0 & 0 & 0 & 0\\
BBSE & \textbf{0.2233} (0.0011) & 0.9551 & 0.4017 (0.0009) & 80.33 & $>0.9999$ & 0.9100\\
NNLS & 0.0675 (0.0007) & 0.5011 & 0.1932 (0.0019) & 38.63 & 0.9999 & 0\\
\RCS{} & 0.0578 (0.0006) & 0.4291 & 0.1683 (0.0017) & 33.65 & 0.8564 & 0\\
\bottomrule
\end{tabular*}
\end{table}

Both plug-in methods often attributed too much of M to target
class 4. The median estimate of $\lambda_2=0.50$ was $0.1054$
for BBSE ($15{,}998$ nonsingular fits) and $0.1053$ for NNLS.
When the rule included M, both methods selected in over half the
batches (\Cref{tab:four}, upper panel). Averaging over the two
choices of cells gives the NNLS FDR estimate (\Cref{prop:precision})
\[
 \frac{7{,}845}{16{,}000}(0.12552)(0.99994)
 +\frac{8{,}155}{16{,}000}(0.60996)(0.52372)
 \simeq0.2244 .
\]
The region allows class 2 to account for most of M. This uncertainty
does not affect H directly, since neither class 2 nor class 4
occurs there. \RCS{} selected
in $96.16\%$ of batches with H alone and in none with H and M,
averaging $29.79$ targets per batch at estimated FDR $0.0592$.
CC selected nothing. Even H alone includes $30\%$ of class 1, so
$r_{\rm cc}$ typically exceeds $0.20$. In this design CC averages
fewer than $0.514$ targets per batch under any cell-based rule
(\Cref{app:four-bound}).

Raising the proposal cutoff to $80.5\%$ reduced both plug-in FDR
estimates to $0.1736$. We also fixed $\btheta=(1,1,0,0)^\top$
in advance. With H and M included in all $16{,}000$ replications,
both plug-in methods had estimated FDR $0.328$ and \RCS{} selected
nothing.

With the $80\%$ rule and $8{,}000$ observations in each pilot
sample and in calibration, \RCS{} yield fell from $0.1489$ to
$0.0477$ (Monte Carlo SE $0.0011$), or from $29.79$ to $9.55$
targets per batch. Estimated FDR fell from $0.0592$ to $0.0175$.

In a second design with two similar target classes (\Cref{app:nnls}),
NNLS selected $38.63$ targets per batch at estimated FDR $0.0675$
and \RCS{} selected $33.65$ at $0.0578$ (\Cref{tab:four}, lower panel).

\subsection{Partially identified class proportions}\label{sec:estimated-study}

Consider three cells and four classes with
\[
 \bG=\begin{pmatrix}
 0.98&0.01&0.010&0.010\\
 0.01&0.98&0.398&0.204\\
 0.01&0.01&0.592&0.786
 \end{pmatrix},\qquad
 \bpi=\begin{pmatrix}0.75\\0.05\\0.10\\0.10\end{pmatrix},\qquad
 \bmu=\begin{pmatrix}0.204\\0.6502\\0.1458\end{pmatrix}.
\]
The first row of $\bG\blambda=\bmu$ fixes $\lambda_1=0.20$.
Eliminating $\lambda_2$ gives $0.582\lambda_3+0.776\lambda_4=0.1358$.
The compatible mixtures form a line segment with endpoints
\[
 \blambda^-=(0.20,17/30,7/30,0)^\top,\qquad
 \blambda^+=(0.20,0.625,0,0.175)^\top .
\]

All methods use BH at $a=39/199$. For rectangular $\widehat{\bP}$,
BBSE$^\dagger$ uses the Moore--Penrose pseudoinverse followed by
clipping and rescaling.

The source target fractions are $0.27\%$, $51.59\%$ and $94.51\%$
in cells 1, 2 and 3. The $80\%$ rule chose cell 3 alone in all
600 source pilot samples. At both endpoints, fewer than $6\%$ of
proposals are non-targets. All three methods selected in over
$99.96\%$ of batches at both batch sizes (\Cref{tab:matched}).

To see when the ambiguity matters, we also use the fixed rule
$\btheta=(0,0.05,1)^\top$, which adds each candidate in cell 2
independently with probability $0.05$. We chose this probability
so that, with $s=0.05\mu_2+\mu_3=0.17831$ and
$s_0=0.0105\lambda_1+0.059\lambda_2$,
\[
 \frac{s_0(\blambda^-)}s\simeq0.1993
 <\alpha=0.20<
 \frac{s_0(\blambda^+)}s\simeq0.2186 .
\]
Both endpoints give the same distribution of source data and test
cells, hence the same activity for each method. For a fixed rule,
FDR equals activity times $s_0/s$ (\Cref{prop:precision}). Thus
FDR control at the nominal level $\alpha$ under $\blambda^+$
requires overall activity at most $0.20/0.21858\simeq91.5\%$.

\begingroup
\setlength{\intextsep}{5pt}
\setlength{\abovecaptionskip}{3pt}
\begin{table}[H]
\centering\small
\caption{The $80\%$ rule chose $\btheta=(0,0,1)^\top$ in every replication.
The fixed rule uses $(0,0.05,1)^\top$. Parentheses give Monte Carlo
standard errors. Bold indicates FDR above $0.20$.}
\label{tab:matched}
\setlength{\tabcolsep}{2pt}
\begin{tabular*}{\linewidth}{@{\extracolsep{\fill}}lrlrrrrr@{}}
\toprule
&&&&\multicolumn{2}{c}{$\blambda^-$}&\multicolumn{2}{c}{$\blambda^+$}\\
\cmidrule(lr){5-6}\cmidrule(l){7-8}
Rule & $m$ & Method & Activity & FDR (SE) & Yield & FDR (SE) & Yield\\
\midrule
$80\%$ & 200 & CC & 0.9997 & 0.0526 ($<0.0001$) & 0.13811 & 0.0566 ($<0.0001$) & 0.13753\\
 &  & BBSE$^\dagger$ & $>0.9999$ & 0.0526 ($<0.0001$) & 0.13813 & 0.0566 ($<0.0001$) & 0.13755\\
 &  & \RCS{} & $>0.9999$ & 0.0526 ($<0.0001$) & 0.13813 & 0.0566 ($<0.0001$) & 0.13755\\
\addlinespace[2pt]
 & 1,000 & CC & $>0.9999$ & 0.0526 ($<0.0001$) & 0.13813 & 0.0566 ($<0.0001$) & 0.13755\\
 &  & BBSE$^\dagger$ & $>0.9999$ & 0.0526 ($<0.0001$) & 0.13813 & 0.0566 ($<0.0001$) & 0.13755\\
 &  & \RCS{} & $>0.9999$ & 0.0526 ($<0.0001$) & 0.13813 & 0.0566 ($<0.0001$) & 0.13755\\
\midrule
Fixed & 200 & CC & 0.0009 & 0.0002 ($<0.0001$) & 0.00019 & 0.0002 ($<0.0001$) & 0.00018\\
 &  & BBSE$^\dagger$ & 0.8313 & 0.1657 (0.0004) & 0.12338 & 0.1817 (0.0004) & 0.12040\\
 &  & \RCS{} & 0.1202 & 0.0240 (0.0003) & 0.02073 & 0.0263 (0.0003) & 0.02023\\
\addlinespace[2pt]
 & 1,000 & CC & $<0.0001$ & $<0.0001$ & $<0.00001$ & $<0.0001$ & $<0.00001$\\
 &  & BBSE$^\dagger$ & 0.9411 & 0.1875 (0.0003) & 0.13508 & \textbf{0.2057} (0.0004) & 0.13182\\
 &  & \RCS{} & 0.0469 & 0.0094 (0.0003) & 0.00720 & 0.0103 (0.0003) & 0.00703\\
\bottomrule
\end{tabular*}
\end{table}
\endgroup

\Needspace{5\baselineskip}
Even with exact $\bP,\bmu$, BBSE$^\dagger$ gives class proportions
$\widehat{\blambda}=(58,151,121,0)^\top/330$ outside the compatible
segment. For the fixed rule, substituting $\widehat{\blambda}$
into $s_0$ gives $0.02884$, below the limiting BH threshold
$as\simeq0.03495$ based on the true cell
probabilities. BBSE$^\dagger$ activity rose from $83.13\%$ at $m=200$
to $94.11\%$ at $m=1{,}000$, giving estimated FDR $0.2057$ at $\blambda^+$.

At $\blambda^+$ and $m=1{,}000$, \RCS{} selected in $4.69\%$ of
batches under the fixed rule, with estimated FDR $0.0103$ and
pFDR $0.2186$. With the $80\%$ rule, estimated pFDR fell to $0.0566$
and the mean number of targets selected rose from $7.03$ to $137.55$.

\section{Discussion and conclusion}\label{sec:discussion}

\RCS{} controls FDR in finite samples even when several class
mixtures yield the same test cell probabilities. In \Cref{sec:cross},
both plug-in methods exceeded the nominal FDR when a non-target
class closely resembled a target class. In that setting, reducing
both pilot samples and the calibration sample from $32{,}000$ to
$8{,}000$ observations each reduced \RCS{} yield by about two
thirds. When the two similar classes were both targets, NNLS
selected more targets than \RCS{} at an estimated FDR below the
nominal level. The all-or-none decision also makes the proposal
rule important. Proposing more targets can reduce the number
ultimately selected (\Cref{sec:estimated-study}). In future work,
we plan to choose $\btheta$ to maximize the worst-case expected
target yield after BH. For each choice of upper bounds on the
proposal rates within non-target classes, a linear program
maximizes the overall proposal probability $\sum_c\mu_c\theta_c$.
We could then use the pilot samples to simulate the calibration
cutoff for each rule and apply \Cref{prop:precision} to compare
yields across compatible mixtures before independent calibration.

\begingroup
\bibliographystyle{plainnat}
\bibliography{sjc}

\begin{thebibliography}{31}
\providecommand{\natexlab}[1]{#1}
\providecommand{\url}[1]{\texttt{#1}}
\expandafter\ifx\csname urlstyle\endcsname\relax
  \providecommand{\doi}[1]{doi: #1}\else
  \providecommand{\doi}{doi: \begingroup \urlstyle{rm}\Url}\fi

\bibitem[Alaiz-Rodr{\'i}guez et~al.(2011)Alaiz-Rodr{\'i}guez,
  Guerrero-Curieses, and Cid-Sueiro]{AlaizRodriguezR2011neurocomputing}
Roc{\'i}o Alaiz-Rodr{\'i}guez, Alicia Guerrero-Curieses, and Jes{\'u}s
  Cid-Sueiro.
\newblock Class and subclass probability re-estimation to adapt a classifier in
  the presence of concept drift.
\newblock \emph{Neurocomputing}, 74\penalty0 (16):\penalty0 2614--2623, 2011.

\bibitem[Angelopoulos et~al.(2025)Angelopoulos, Bates, Cand{\`e}s, Jordan, and
  Lei]{AngelopoulosAN2025aoas}
Anastasios~N. Angelopoulos, Stephen Bates, Emmanuel~J. Cand{\`e}s, Michael~I.
  Jordan, and Lihua Lei.
\newblock Learn then test: Calibrating predictive algorithms to achieve risk
  control.
\newblock \emph{The Annals of Applied Statistics}, 19\penalty0 (2):\penalty0
  1641--1662, 2025.

\bibitem[Bai and Jin(2026)]{BaiT2026arxiv}
Tian Bai and Ying Jin.
\newblock Conformal selective prediction with general risk control, 2026.
\newblock URL \url{https://arxiv.org/abs/2603.24704}.
\newblock {\em Preprint arXiv:2603.24704}.

\bibitem[Bates et~al.(2023)Bates, Cand{\`e}s, Lei, Romano, and
  Sesia]{BatesS2023aos}
Stephen Bates, Emmanuel~J. Cand{\`e}s, Lihua Lei, Yaniv Romano, and Matteo
  Sesia.
\newblock Testing for outliers with conformal $p$-values.
\newblock \emph{The Annals of Statistics}, 51\penalty0 (1):\penalty0 149--178,
  2023.

\bibitem[Benjamini and Hochberg(1995)]{BenjaminiY95jrsssb}
Yoav Benjamini and Yosef Hochberg.
\newblock Controlling the false discovery rate: A practical and powerful
  approach to multiple hypothesis testing.
\newblock \emph{Journal of the Royal Statistical Society Series B: Statistical
  Methodology}, 57\penalty0 (1):\penalty0 289--300, 1995.

\bibitem[Berger and Boos(1994)]{BergerRL1994jasa}
Roger~L. Berger and Dennis~D. Boos.
\newblock {P} values maximized over a confidence set for the nuisance
  parameter.
\newblock \emph{Journal of the American Statistical Association}, 89\penalty0
  (427):\penalty0 1012--1016, 1994.

\bibitem[Cauchois et~al.(2024)Cauchois, Gupta, Ali, and
  Duchi]{CauchoisM2024jasa}
Maxime Cauchois, Suyash Gupta, Alnur Ali, and John~C. Duchi.
\newblock Robust validation: Confident predictions even when distributions
  shift.
\newblock \emph{Journal of the American Statistical Association}, 119\penalty0
  (548):\penalty0 3033--3044, 2024.

\bibitem[Charnes and Cooper(1962)]{CharnesA1962nrlq}
Abraham Charnes and William~W. Cooper.
\newblock Programming with linear fractional functionals.
\newblock \emph{Naval Research Logistics Quarterly}, 9\penalty0
  (3--4):\penalty0 181--186, 1962.

\bibitem[Choi(2026{\natexlab{a}})]{Choi2026arxiv_jtscb}
Seungjin Choi.
\newblock Conformal {Bayes} under continuous label shift: Sensitivity analysis
  and the limits of exact validity, 2026{\natexlab{a}}.
\newblock URL \url{https://arxiv.org/abs/2609.27976}.
\newblock {\em Preprint arXiv:2609.27976}.

\bibitem[Choi(2026{\natexlab{b}})]{Choi2026arxiv_nccs}
Seungjin Choi.
\newblock Conformal selection under prevalence shift: {FDR} bounds and finite
  calibration, 2026{\natexlab{b}}.
\newblock URL \url{https://arxiv.org/abs/2606.22336}.
\newblock {\em Preprint arXiv:2606.22336}.

\bibitem[Choi(2026{\natexlab{c}})]{Choi2026arxiv_rs}
Seungjin Choi.
\newblock Robust selection under partially identified label shift,
  2026{\natexlab{c}}.
\newblock URL \url{https://arxiv.org/abs/2612.14185}.
\newblock {\em Preprint arXiv:2612.14185}.

\bibitem[Choi(2026{\natexlab{d}})]{Choi2026eiml}
Seungjin Choi.
\newblock Conformal {Bayes} under label shift: Post-hoc calibration vs.
  in-training adaptation.
\newblock In \emph{ICML 2026 Workshop on Epistemic Intelligence in Machine
  Learning}, 2026{\natexlab{d}}.
\newblock URL \url{https://arxiv.org/abs/2606.11865}.

\bibitem[Clopper and Pearson(1934)]{ClopperCJ1934biometrika}
C.~J. Clopper and E.~S. Pearson.
\newblock The use of confidence or fiducial limits illustrated in the case of
  the binomial.
\newblock \emph{Biometrika}, 26\penalty0 (4):\penalty0 404--413, 1934.

\bibitem[Forman(2006)]{FormanG2006sigir}
George Forman.
\newblock Tackling concept drift by temporal inductive transfer.
\newblock In \emph{Proceedings of the ACM SIGIR Conference on Research and
  Development in Information Retrieval (SIGIR)}, 2006.

\bibitem[Garg et~al.(2020)Garg, Wu, Balakrishnan, and Lipton]{GargS2020neurips}
Saurabh Garg, Yifan Wu, Sivaraman Balakrishnan, and Zachary~C. Lipton.
\newblock A unified view of label shift estimation.
\newblock In \emph{Advances in Neural Information Processing Systems
  (NeurIPS)}, 2020.

\bibitem[Gazin et~al.(2025)Gazin, Heller, Marandon, and
  Roquain]{GazinU2025jrssb}
Ulysse Gazin, Ruth Heller, Ariane Marandon, and Etienne Roquain.
\newblock Selecting informative conformal prediction sets with false coverage
  rate control.
\newblock \emph{Journal of the Royal Statistical Society Series B: Statistical
  Methodology}, 87\penalty0 (4):\penalty0 909--929, 2025.

\bibitem[Jin and Cand{\`e}s(2023)]{JinY2023jmlr}
Ying Jin and Emmanuel~J. Cand{\`e}s.
\newblock Selection by prediction with conformal p-values.
\newblock \emph{Journal of Machine Learning Research}, 24:\penalty0 1--41,
  2023.

\bibitem[Jin and Cand{\`e}s(2026)]{JinY2026biometrika}
Ying Jin and Emmanuel~J. Cand{\`e}s.
\newblock Model-free selective inference under covariate shift via weighted
  conformal p-values.
\newblock \emph{Biometrika}, 113\penalty0 (1), 2026.

\bibitem[Jin et~al.(2023)Jin, Ren, and Cand{\`e}s]{JinY2023pnas}
Ying Jin, Zhimei Ren, and Emmanuel~J. Cand{\`e}s.
\newblock Sensitivity analysis of individual treatment effects: A robust
  conformal inference approach.
\newblock \emph{Proceedings of the National Academy of Sciences, USA},
  120\penalty0 (6), 2023.

\bibitem[Kim et~al.(2026)Kim, Lee, Jadamba, Choi, and Shin]{KimJY2026copa}
Juyeon Kim, Hyeonsu Lee, Erkhembayar Jadamba, Seungjin Choi, and Hyunjin Shin.
\newblock Target-aligned full conformal {Bayes} under continuous label shift.
\newblock In \emph{Proceedings of the International Symposium on Conformal and
  Probabilistic Prediction with Applications (COPA)}, 2026.

\bibitem[Lee et~al.(2025)Lee, Kim, Jadamba, Choi, and
  Shin]{LeeHS2025reliableML}
Hyeonsu Lee, Juyeon Kim, Erkhembayar Jadamba, Seungjin Choi, and Hyunjin Shin.
\newblock Conformal prediction for molecular properties under label shift.
\newblock In \emph{NeurIPS 2025 Workshop on Reliable ML from Unreliable Data},
  2025.

\bibitem[Li et~al.(2026)Li, Han, and Ma]{LiM2026neurips}
Mushan Li, Kihyun Han, and Yanyuan Ma.
\newblock From matrix inversion to constraints: Provably tighter confidence
  regions for importance weights in label shift.
\newblock In \emph{Advances in Neural Information Processing Systems
  (NeurIPS)}, 2026.

\bibitem[Lim(2026)]{LimR2026arxiv}
Ryan Lim.
\newblock Almost controlled: The {FDR} of {Benjamini--Hochberg} on weighted
  conformal p-values, 2026.
\newblock URL \url{https://arxiv.org/abs/2611.21509}.
\newblock {\em Preprint arXiv:2611.21509}.

\bibitem[Lipton et~al.(2018)Lipton, Wang, and Smola]{LiptonZ2018icml}
Zachary~C. Lipton, Yu-Xiang Wang, and Alexander~J. Smola.
\newblock Detecting and correcting for label shift with black box predictors.
\newblock In \emph{Proceedings of the International Conference on Machine
  Learning (ICML)}, 2018.

\bibitem[Podkopaev and Ramdas(2021)]{PodkopaevA2021uai}
Aleksandr Podkopaev and Aaditya Ramdas.
\newblock Distribution-free uncertainty quantification for classification under
  label shift.
\newblock In \emph{Proceedings of the Annual Conference on Uncertainty in
  Artificial Intelligence (UAI)}, 2021.

\bibitem[Si et~al.(2024)Si, Park, Lee, Dobriban, and Bastani]{SiW2024iclr}
Wenwen Si, Sangdon Park, Insup Lee, Edgar Dobriban, and Osbert Bastani.
\newblock {PAC} prediction sets under label shift.
\newblock In \emph{Proceedings of the International Conference on Learning
  Representations (ICLR)}, 2024.

\bibitem[Storey(2003)]{StoreyJD2003aos}
John~D. Storey.
\newblock The positive false discovery rate: A {Bayesian} interpretation and
  the q-value.
\newblock \emph{The Annals of Statistics}, 31\penalty0 (6):\penalty0
  2013--2035, 2003.

\bibitem[Tamer(2010)]{TamerE2010are}
Elie Tamer.
\newblock Partial identification in econometrics.
\newblock \emph{Annual Review of Economics}, 2:\penalty0 167--195, 2010.

\bibitem[Tibshirani et~al.(2019)Tibshirani, Barber, Cand{\`e}s, and
  Ramdas]{TibshiraniR2019neurips}
Ryan~J. Tibshirani, Rina~Foygel Barber, Emmanuel~J. Cand{\`e}s, and Aaditya
  Ramdas.
\newblock Conformal prediction under covariate shift.
\newblock In \emph{Advances in Neural Information Processing Systems
  (NeurIPS)}, 2019.

\bibitem[Wang and Ramdas(2022)]{WangR2022jrsssb}
Ruodu Wang and Aaditya Ramdas.
\newblock False discovery rate control with e-values.
\newblock \emph{Journal of the Royal Statistical Society Series B: Statistical
  Methodology}, 84\penalty0 (3):\penalty0 822--852, 2022.

\bibitem[Zhao et~al.(2023)Zhao, Zhao, Su, and Sun]{ZhaoG2023arxiv}
Guanlan Zhao, Zinan Zhao, Zhonggen Su, and Wenguang Sun.
\newblock {Learn-Then-Select}: Prediction-dependent inference for selective
  classification under label shift, 2023.
\newblock URL \url{https://arxiv.org/abs/2311.03811}.
\newblock {\em Preprint arXiv:2311.03811}.

\end{thebibliography}
\endgroup

\clearpage
\appendix
\crefalias{section}{appendix}
\crefalias{subsection}{appendix}

\section{Construction of the joint confidence region}\label{app:region}

\subsection{Normalizing the importance weights}\label{app:normalization}

We apply the matrix constraints of \citet{LiM2026neurips} to a
$d\times K$ table of cell and class probabilities. We seek one
region covering all compatible importance weights. Individual
weights can be very large for rare source classes. Since a common
scale cancels in \eqref{eq:ratio}, we work on the simplex $\Del$.

For $\bw\in\Om_{\rm raw}$, let $\zeta=1/(\bm1^\top\bw)$ and
$\bv=\bv(\bw)=\zeta\bw$. Multiplying $\bP\bw=\bmu$ by $\zeta$
and summing over cells gives
\begin{equation}\label{eq:normalized-mixture}
 \bP\bv=\zeta\bmu,\qquad \zeta=\bpi^\top\bv\in(0,1].
\end{equation}
Conversely, every solution in $\Del$ gives $\bw=\bv/\zeta\in\Om_{\rm raw}$
and $\lambda_k=\pi_kv_k/\zeta$ since all $\pi_k>0$.

\subsection{Simultaneous Clopper--Pearson intervals}\label{app:intervals}

Sampling variation can prevent the pilot frequencies from satisfying
\eqref{eq:normalized-mixture} at the true weights. We bound each
probability separately. A source observation contributes to
$N^P_{ck}$ if it falls in cell $c$ and class $k$, an event of
probability $P_{ck}$. A test observation contributes to $N^Q_c$ if
it falls in cell $c$, with probability $\mu_c$. Independence across
observations makes each count a sum of independent Bernoulli variables,
\[
 N^P_{ck}\sim\operatorname{Binomial}(n_P,P_{ck}),\qquad
 N^Q_c\sim\operatorname{Binomial}(n_Q,\mu_c).
\]
These are marginal laws. Counts within a table are dependent.
Write $\widehat P_{ck}=N^P_{ck}/n_P$ and $\widehat\mu_c=N^Q_c/n_Q$.

For either count, write $B\sim\operatorname{Binomial}(N,q)$.
If we observe $0<b<N$ successes, very small values of $q$ make
$B\ge b$ unlikely and very large values make $B\le b$ unlikely.
The two-sided Clopper--Pearson interval
$[q^-(b),q^+(b)]$ \citep{ClopperCJ1934biometrika} assigns half of the
allowed error probability $\eta$ to each tail. Its endpoints solve
\[
 \Prb_{q=q^-(b)}(B\ge b)=\eta/2 \quad(b>0),\qquad
 \Prb_{q=q^+(b)}(B\le b)=\eta/2 \quad(b<N),
\]
with $q^-(0)=0$ and $q^+(N)=1$. For computation, let $F^{-1}_{a,b}$
denote the quantile function of the $\operatorname{Beta}(a,b)$
distribution. The binomial tail identities give
\[
 q^-(b)=F^{-1}_{b,N-b+1}(\eta/2)\quad(b>0),\qquad
 q^+(b)=F^{-1}_{b+1,N-b}(1-\eta/2)\quad(b<N).
\]
Each event
$q^-(B)>q$ or $q^+(B)<q$ lies in a tail of probability at most $\eta/2$,
so $\Prb_q\{q^-(B)\le q\le q^+(B)\}\ge1-\eta$.

We allocate half of $\delta$ to each pilot sample. For the $dK$ source
intervals $[P^-_{ck},P^+_{ck}]$ we use $\eta=\delta/(2dK)$, and
for the $d$ test intervals $[\mu_c^-,\mu_c^+]$ we use
$\eta=\delta/(2d)$. Let $\mathcal E$ be the event that every interval
contains its population probability. By the union bound,
$\Prb(\mathcal E^c)\le dK\,\delta/(2dK)+d\,\delta/(2d)=\delta$.
No independence between intervals is required.

\subsection{From interval overlap to simultaneous coverage}\label{app:matrix}

Consider a pair $(\bv,\zeta)$ with $\bv\in\Del$ and $0\le\zeta\le1$.
In cell $c$, \eqref{eq:normalized-mixture} requires
$\sum_k P_{ck}v_k=\zeta\mu_c$. Since $v_k$ and $\zeta$ are
nonnegative, the pilot intervals give the following bounds
\[
 \underbrace{\left[\sum_k P^-_{ck}v_k,\ \sum_k P^+_{ck}v_k\right]}
             _{\text{source bounds on the reweighted cell mass}}
 \qquad\text{and}\qquad
 \underbrace{[\zeta\mu_c^-,\ \zeta\mu_c^+]}
             _{\text{test bounds on the same mass}} .
\]
As the entries vary freely within their bounds, each side of the
row equation ranges over its entire interval.
Thus a row equation is feasible exactly when the intervals overlap.
By the criterion of \citet{LiM2026neurips}, each lower
endpoint must be at most the other upper endpoint.

The \emph{same} $\zeta$ must work in every cell because it scales
all the weights together. Summing the source intervals over cells
gives lower and upper bounds $\pi^-_k=\sum_c P^-_{ck}$ and
$\pi^+_k=\min\{1,\sum_c P^+_{ck}\}$ on $\pi_k$. These also bound
$\zeta=\bpi^\top\bv$. Combining all the constraints gives the
polytope
\begin{equation}\label{eq:pilotregion}
\begin{split}
 \vhat=\bigl\{(\bm v,\zeta):\;&\bm v\in\Del,\quad 0\le\zeta\le1,\\
 &\sum_k P^-_{ck}v_k\le\zeta\mu_c^+,\quad
   \sum_k P^+_{ck}v_k\ge\zeta\mu_c^-\quad(1\le c\le d),\\
 &(\bm\pi^-)^\top\bm v\le\zeta\le(\bm\pi^+)^\top\bm v\bigr\}.
\end{split}
\end{equation}
Projecting out $\zeta$ gives
$\what=\{\bv:(\bv,\zeta)\in\vhat\text{ for some }\zeta\}$.
Rowwise overlap is exact for the entrywise bounds, but the region
can be conservative since compatible choices in separate rows need
not form probability tables of total mass one.

On $\mathcal E$, take any $\bw\in\Om_{\rm raw}$ and normalize it as in
\eqref{eq:normalized-mixture}. Both intervals in every cell contain
$(\bP\bv)_c=\zeta\mu_c$, and the class bounds contain $\bpi$.
Thus $(\bv,\zeta)\in\vhat$ for every compatible mixture on the same
event of probability at least $1-\delta$. This proves
\eqref{eq:coverage}.

\section{Computing the robust conformal ratio and applying BH}\label{app:ratio}

\subsection{One linear program per non-target class}\label{app:charnes}

For any proposal rule, we can compute $\rrob$ by maximizing
\eqref{eq:ratio} for each $k\in\Kzero$ under \eqref{eq:pilotregion}.
Let $\bm x=(\bv,\zeta)$ and write $\vhat$ as
$\bm M\bm x\le\bm h$, $\bm F\bm x=\bm f$, $\bm x\ge0$.
For the $k$th unit vector $\bm e_k$, set
$\bm b_k=(\Bcalvec+\bm e_k,0)$ and $\bm d_k=(\Ncalvec+\bm e_k,0)$.
If all classes appear in calibration, $\bm d_k^\top\bm x\ge\min_l\Ncal{l}>0$.
If a class is absent, minimize each denominator over $\vhat$.
Any zero minimum gives $\rrob=1$ by the convention in
\eqref{eq:ratio}. An absent class alone need not force this result.

For positive denominators, the Charnes--Cooper transformation
\citep{CharnesA1962nrlq} sets $u=1/(\bm d_k^\top\bm x)$ and
$\bm y=u\bm x$. For each non-target class we solve the linear program
\begin{equation}\label{eq:cc}
 \max_{\bm y,u\ge0}\ \bm b_k^\top\bm y
 \quad\text{subject to}\quad
 \bm M\bm y\le u\bm h,\quad\bm F\bm y=u\bm f,\quad
 \bm d_k^\top\bm y=1 .
\end{equation}
The transformed simplex constraint gives $\sum_{l=1}^K y_l=u$.
If $u=0$, all $K$ weight coordinates vanish, contradicting
$\bm d_k^\top\bm y=1$. Thus $\bm x=\bm y/u$ recovers a feasible
point with $r(\bv,k)=\bm b_k^\top\bm y$. The largest optimum over
$k\in\Kzero$ equals $\rrob$. A vertex of $\what$ attains it because
the ratio at a convex combination is a denominator-weighted average
of the component ratios.

\subsection{Bounding the robust conformal ratio numerically}\label{app:numerics}

A feasible primal value gives only a lower bound on the maximum.
Using it can lead to excess selections. We derive an upper bound
from dual multipliers and use $\rbar=1$ if no tighter bound is available.

In the simulations we used the conservative bound $\rbar=1$ if
any class was absent from calibration. Otherwise every denominator
is at least $\min_k\Ncal{k}$, so $u\le U=1/\min_k\Ncal{k}$. Since
$0\le v_l,\zeta\le1$, all coordinates of $\bm y$ also lie in $[0,U]$.
Write \eqref{eq:cc} with $\bm z=(\bm y,u)$ as maximizing
$\bm g^\top\bm z$ subject to $\bm z\ge\bm0$, $\bm H\bm z\le\bm0$
and $\bm E\bm z=\bm e$, where the last row of $\bm E$ enforces
$\bm d_k^\top\bm y=1$ and $\bm e$ is the last unit vector. For any
$\bm\tau\ge\bm0$ and $\bm\sigma$, put
$\bm\Delta=\bm g-\bm H^\top\bm\tau-\bm E^\top\bm\sigma$. Every
feasible $\bm z$ satisfies
\[
 \bm g^\top\bm z
 =\bm\tau^\top\bm H\bm z+\bm\sigma^\top\bm E\bm z+\bm\Delta^\top\bm z
 \le\bm e^\top\bm\sigma+U\sum_i\max\{0,\Delta_i\}.
\]
We evaluated the bound at the solver's dual multipliers after
clipping the inequality multipliers at zero. We took the largest
bound over non-target classes, added $10^{-9}$ and capped the result
at one. The term $U\sum_i\max\{0,\Delta_i\}$ accounts for any
positive components of the dual residual in exact arithmetic.
The padding is a numerical precaution. A formal floating-point
guarantee requires an outer enclosure of the weight region and
conservative rounding of the bound and the BH cutoff.

When every class appears, \eqref{eq:simplex} supplies another
upper bound. Replacing any verified $\rbar$ by
$\min\{\rbar,r_{\rm cc}\}$ preserves validity and the matched
selection guarantee of \Cref{prop:classwise}.

\subsection{Why BH uses the full test batch}\label{app:all-bh}

Applying BH only to proposals replaces $aR_{\rm prop}/m$ by $a$.
Suppose both populations assign probabilities $0.05$, $0.05$ and
$0.90$ to a high-scoring target, a high-scoring non-target and a
low-scoring non-target, respectively. Use known unit weights,
$\alpha=a=0.10$, $n=99$ and $m=100$.

Prespecify the rule that proposes only high scores.
The number of high-scoring calibration non-targets is
$B\sim\operatorname{Bin}(99,0.05)$, so $\rrob=(B+1)/100$.
BH restricted to proposals selects all high scores if $B\le9$
and at least one test score is high. Half of the high scores are
non-targets in the population. By independence,
\[
 \FDR=\tfrac12\Prb(B\le9)(1-0.90^{100})\simeq0.4867.
\]

\section{Sensitivity analysis, a CC yield bound and simulation details}\label{app:simulation}

\subsection{Sensitivity to the proposal rule and the class mixture}
\label{app:nnls}

In the first configuration of \Cref{sec:cross}, small changes in
the cutoff affect how often the rule includes M. At $79.5\%$,
estimated FDR was $0.2763$ for BBSE and $0.2764$ for NNLS.
At $80.5\%$ both estimates fell to $0.1736$. Fixing H alone
gave estimated FDR $0.1255$ for both methods and $0.1216$ for
\RCS{}. All three selected more than 61 targets per batch.
With the original $80\%$ rule, reducing the BH level for both
plug-in methods to $a$ gave estimated FDR $0.2228$ for each.

Interchanging $\lambda_2$ and $\lambda_4$ leaves the source
pilot distribution unchanged but makes M safer. With the
$80\%$ rule, both plug-in methods then selected $75.39$ targets
per batch at estimated FDR $0.0818$. \RCS{} selected $29.21$
at FDR $0.0580$.

For the lower panel of \Cref{tab:four}, the two similar classes
are both targets. We used
\[
 \bG=\begin{pmatrix}
 0&0.25&0.838&0.838\\
 0&0.75&0.160&0.160\\
 0.5&0&0.0011&0.0009\\
 0.5&0&0.0009&0.0011
 \end{pmatrix},\quad
 \bpi=\begin{pmatrix}0.21\\0.04\\0.375\\0.375\end{pmatrix},\quad
 \blambda=\begin{pmatrix}0.30\\0.24\\0.23\\0.23\end{pmatrix}.
\]
In $97.86\%$ of replications, inversion gave a negative weight
for one target class. Clipping and rescaling reduced the median
estimate of $\lambda_2$ from $0.2396$ to $0.0325$. NNLS gave
a median of $0.2400$, equal to the true proportion to four
decimal places.

\subsection{A uniform bound on class-conditional yield}
\label{app:four-bound}

Let $T_{\rm CC}$ count the targets selected by CC. In the
upper panel of \Cref{tab:four}, with $n=32{,}000$, $m=200$ and
$\alpha=0.20$, we have $\E_\lambda[T_{\rm CC}]<0.514$ for
every cell-based rule allowed in \Cref{sec:pilot-samples}.

Fix the pilot samples and $\btheta$. Since
\[
 0.60\bG_{\cdot1}+0.40\bG_{\cdot2}
 =(0.18,0.38,0.408,0.032)^\top\ge0.50\bmu
\]
componentwise, multiplication by $\btheta^\top$ gives
$\max(\rho_1,\rho_2)\ge s/2$. Choose a non-target class $k$
attaining this maximum. If $s=s_0$, yield is zero. Otherwise,
given that a test candidate is a proposed target, let
$J\sim\operatorname{Bin}(199,s)$ count the other proposals.
The calibration counts $N=\Ncal{k}$ and $B=\Bcal{k}$
are independent of $J$ and satisfy
$N\sim\operatorname{Bin}(n,\pi_k)$ and
$B\mid N\sim\operatorname{Bin}(N,\rho_k)$.
Selection requires
\[
 \frac{1+B}{1+N}\le r_{\rm cc}\le
 \alpha\frac{1+J}{m}=\frac{1+J}{1{,}000}.
\]

Suppose $s\in[l,h]$ and $N\in[L,U]$. Conditional on $N$,
$B$ stochastically dominates $B'\sim\operatorname{Bin}(L,l/2)$,
and $J$ is stochastically dominated by
$J'\sim\operatorname{Bin}(199,h)$. Taking $B',J'$ independent
and using $m(s-s_0)\le200h$, we bound the target count by
\[
 \E_\lambda[T_{\rm CC}\mid\calD,N]\le
 200h\Prb\{1{,}000(1+B')\le(1+U)(1+J')\}.
\]
We partition $[0,1]$ into intervals of width $0.001$ and the
ranges $[8{,}800,10{,}400]$ and $[450,850]$ for classes 1 and 2
into blocks of 60 consecutive integers, shortening the last
block if necessary. For each class we maximize the bound over
intervals and blocks and add 200 times the binomial probability
that $N$ lies outside its range. The resulting upper bounds,
rounded up, are $0.437986998$ and $0.513937220$. Taking the
larger bound and averaging over the pilot samples proves the claim.

For each block, we sum over $J'=j$ from 0 to 199. The inner
probability is the binomial CDF of $B'$ at
$\lfloor(1+U)(1+j)/1{,}000\rfloor-1$, or zero for a negative cutoff.
We bound each factor in the sum using integer arithmetic. For
$b$ trials, assign weight $10^{21}$ to a mode, multiply by successive
probability ratios moving outward and round down at each step.
Each ratio is at most one, so each weight falls short by at most $b$.
We add $b$ to a single weight and $b(b+1)$ to a CDF or tail sum,
then divide by the uncorrected sum of rounded weights. This gives
upper bounds for both the joint event and the tails of $N$.

\subsection{Simulation details}\label{app:simulation-details}

We used Python 3.12.16, NumPy 2.3.5 (PCG64) and SciPy 1.17.0.
For BBSE we used NumPy's \texttt{linalg.solve}, checking singularity
on the integer source counts in the upper panel of \Cref{tab:four}.
We used \texttt{linalg.pinv} for BBSE$^\dagger$ and SciPy's
\texttt{nnls} on the pilot frequencies for NNLS.
We solved \eqref{eq:cc} with HiGHS, using primal and dual feasibility
tolerances of $10^{-9}$ in \Cref{tab:four} and the defaults in
\Cref{tab:matched}. We computed CC cutoffs by integer arithmetic
to retain ties. We integrated over test batches by \eqref{eq:tails}
and computed standard errors across independent pilot pairs.

For each replication $j$, we initialized NumPy's \texttt{SeedSequence}
with the tuple given below and passed each child returned by
\texttt{spawn} to \texttt{default\_rng}. Replication and stream indices
start at zero. Multinomial draws follow cell order, then class order
within each cell for labeled samples.

In \Cref{tab:four} each pilot pair has one calibration sample.
For the upper panel, $(3926122518,h,n,j)$ with \texttt{spawn(4)}
assigns streams 0, 1 and 2 to the source pilot sample, test pilot
sample and calibration sample. After exploratory runs we used
fresh samples for $h=0$ ($16{,}000$ replications), shared across
rules. We used $h=1$ for $n=8{,}000$ and $h=4$ for the interchanged
test proportions ($4{,}000$ replications each). For the lower panel,
$(3926122507,n,j)$ with \texttt{spawn(6)} assigns stream 0 to both
pilot samples, source first, and stream 1 to calibration.

In \Cref{tab:matched} we used $(2026122501,n,j)$ with
\texttt{spawn(3)} for $j=0,\ldots,599$. Stream 0 generated both
pilot samples, source first, and stream 1 generated 12 calibration
samples per pair. For the fixed rule, stream 2 generated proposal
counts in a single binomial call on each full $3\times4$ calibration
table, with row probabilities $(0,0.05,1)$ for every class. Both rules used the same
samples. We reused each calibration ratio at both batch sizes and
endpoints and averaged the 12 results within each pilot pair.

\section{Proofs and supplementary results for \texorpdfstring{\Cref{sec:validity}}{Section 5}}\label{app:proofs}

\subsection{\texorpdfstring{\Cref{lem:risk}}{Lemma 1} (Risk-adjusted e-values under fine-label shift)}
\label{app:proof-risk}

\begin{proof}
Fix $\blambda\in\Lambda$ and pilot samples $\calD$ for which
$\bv(\bw^\star)\in\what$. If Step~1 stops, all e-values are zero.
Otherwise, the rule is fixed and $E_j(1-Z_j)$ can be positive
only on $F_j=\{A_j=1,Z_j=0\}$. We adapt the weighted exchangeability
argument of \citet{TibshiraniR2019neurips} and \citet{BaiT2026arxiv}
to the unobserved test class.

Randomly permute the $n$ calibration triples
$(\widetilde C_i,\widetilde Y_i,\widetilde U_i)$ and the test
triple $(C_j,Y_j,U_j)$, using $Y_j$ only in the proof. Write
$\mathcal B$ for the resulting pool, $(C_i',Y_i',U_i')$ for its
entries and $I$ for the position of the test triple. Each position
is equally likely before we observe $\mathcal B$, even if some
triples coincide.

By \Cref{assump:fine}, $Q_\lambda(C=c,Y=k)=P_{ck}w_k^\star$,
and $U$ is independently uniform in both populations. Thus only
the test position contributes a density ratio. Relative to $n+1$
independent source triples, the joint density of $\mathcal B$
and $\{I=i\}$ is $w_i'/(n+1)$, where $w_i'=w^\star_{Y_i'}$.
Normalizing over positions gives
\[
 \Prb_\lambda(I=i\mid\mathcal B,\calD)=\frac{w_i'}{W},
 \qquad W=\sum_{\ell=1}^{n+1}w_\ell'.
\]
The realized test class has positive weight almost surely, so
$W>0$. Summing over the positions of proposed non-targets gives
\[
 q=\Prb_\lambda(F_j\mid\mathcal B,\calD)
   =\frac{\sum_{i=1}^{n+1}w_i' A(C_i',U_i')\ind\{Y_i'\in\Kzero\}}{W}.
\]

The additional step for \RCS{} is to bound $q$ without knowing
$Y_j$ or $\bw^\star$. On $F_j$, the test candidate belongs to
class $k=Y_j\in\Kzero$ and adds $w_k^\star$ to both sums. Thus
\[
 q=\frac{\Bcalvec^\top\bw^\star+w_k^\star}
         {\Ncalvec^\top\bw^\star+w_k^\star}
   =r(\bw^\star,k)
   =r\bigl(\bv(\bw^\star),k\bigr)
   \le\rrob
   \qquad\text{on }F_j .
\]
The common scale cancels, and the maximization in \eqref{eq:ratio}
includes both the true normalized weights and class $k$. Changing
the test position can change $\rrob$ but leaves $q$ fixed.
Since $q\le\rrob$ at every possible test position for which
$F_j$ occurs, for $q>0$ we have
\[
 \E_\lambda[E_j(1-Z_j)\mid\mathcal B,\calD]
 =\E_\lambda\!\left[\ind\{F_j\}\frac{1}{\rrob}
                      \,\middle|\,\mathcal B,\calD\right]
 \le\frac{\Prb_\lambda(F_j\mid\mathcal B,\calD)}{q}=1.
\]
If $q=0$, the product vanishes almost surely. Averaging over the
pool gives \eqref{eq:risk}. The bound also holds for any verified
upper bound $\rbar\in[\rrob,1]$ since $A_j(1/\rbar)\le E_j$
for every realization of the calibration sample and any
randomization used to compute $\rbar$.
\end{proof}

\subsection{Class-conditional InfoSP, Learn-Then-Select and CC}\label{app:infosp}

Let $p_j(k)$ be the p-value for candidate $j$ calibrated within
class $k$. In InfoSP \citep{GazinU2025jrssb}, the prediction
set $\mathcal C_j(\tau)=\{k:p_j(k)>\tau\}$ is informative for
our problem if it excludes all non-target classes. Since
\[
 \mathcal C_j(\tau)\cap\Kzero=\varnothing
 \quad\Longleftrightarrow\quad
 p_j(k)\le\tau\ \text{for every }k\in\Kzero,
\]
the smallest such threshold is $q_j=\max_{k\in\Kzero}p_j(k)$.

Learn-Then-Select \citep{ZhaoG2023arxiv} calibrates a tentative
label $b$ separately for each possible error $k\to b$. The
reference sample for this direction contains observations of
true class $k$ with tentative label $b$. If $b$ is the only
target label, every observation has tentative label $b$.
The reference sample then contains all $\Ncal{k}$ observations
of class $k$, and the directional maximum is over $k\ne b$,
precisely the non-target classes.

Use the binary score $A$ in \eqref{eq:proposal} with one draw
per observation shared across labels. Counting all ties, both
calibrations give, for $k\in\Kzero$,
\[
 p_j(k)=
 \frac{1+\sum_{i:\,\widetilde Y_i=k}\ind\{\widetilde A_i\ge A_j\}}
      {\Ncal{k}+1}
 =
 \begin{cases}
 (\Bcal{k}+1)/(\Ncal{k}+1),&A_j=1,\\
 1,&A_j=0.
 \end{cases}
\]
For a proposal the sum counts the scores tied at one. Otherwise
it counts the entire class. Thus $q_j=r_{\rm cc}$ for proposals
and $q_j=1$ otherwise. Applying ordinary BH to all $m$ values
gives CC.

The InfoSP guarantee assumes distinct scores. Learn-Then-Select
breaks ties at random and also offers an adaptive BH procedure
\citep{ZhaoG2023arxiv}. The comparison in \Cref{prop:classwise}
is with CC at a common fixed level. It makes no claim about
the adaptive procedure.

\subsection{\texorpdfstring{\Cref{prop:classwise}}{Proposition 1} (Class-conditional calibration and the weight region)}
\label{app:proof-classwise}

\begin{proof}
Fix $k\in\Kzero$ and add a proposed candidate to the calibration
sample as a member of class $k$. The augmented counts in class
$\ell$ are
\[
 N'_\ell=\Ncal{\ell}+\ind\{\ell=k\},\qquad
 B'_\ell=\Bcal{\ell}+\ind\{\ell=k\}.
\]
In each nonempty class, the fraction $B'_\ell/N'_\ell$ of proposed
non-targets is at most $r_{\rm cc}$. For class $k$ this follows
from \eqref{eq:classwise}. For any other non-target class with
$\Ncal{\ell}>0$, we have
\[
 \frac{\Bcal{\ell}}{\Ncal{\ell}}
 \le\frac{\Bcal{\ell}+1}{\Ncal{\ell}+1}
 \le r_{\rm cc},
\]
since $\Bcal{\ell}\le\Ncal{\ell}$. For target classes the fraction
is zero. Whenever the total weight is positive, the ratio in
\eqref{eq:ratio} is a weighted average of these fractions, so
\[
 r(\bw,k)
 =\frac{\sum_\ell w_\ell B'_\ell}{\sum_\ell w_\ell N'_\ell}
 =\sum_{\ell:N'_\ell>0}
   \frac{w_\ell N'_\ell}{\sum_h w_hN'_h}\,
   \frac{B'_\ell}{N'_\ell}
 \le r_{\rm cc}.
\]

Now pool candidate $j$ with the calibration sample as in the proof
of \Cref{lem:risk}. Let $F_j=\{A_j=1,Z_j=0\}$ and
$q=\Prb_\lambda(F_j\mid\mathcal B,\calD)$. On $F_j$, take
$k=Y_j$ and use the true importance weights $\bw^\star$.
Since $w^\star_{Y_j}>0$ almost surely, the candidate alone
ensures a positive denominator, even if some classes are absent
from calibration. Hence
\[
 q=r(\bw^\star,Y_j)\le r_{\rm cc}\qquad\text{on }F_j .
\]
As in \Cref{app:proof-risk}, $q$ is fixed given the pool, even
though $r_{\rm cc}$ may vary with the test position. For
$E_j=A_j/r_{\rm cc}$ and $q>0$,
\[
 \E_\lambda[E_j(1-Z_j)\mid\mathcal B,\calD]
 \le\Prb_\lambda(F_j\mid\mathcal B,\calD)/q=1.
\]
For $q=0$ the expectation vanishes. Averaging gives \eqref{eq:risk}
for CC, so the proof of \Cref{thm:fdr} applies without any coverage
condition. In particular, CC may use $a=\alpha$.

Suppose every class appears in calibration. The denominator is
positive throughout $\Del$, and each $k\in\mathcal K_{\max}$
gives $r(\bm e_k,k)=(\Bcal{k}+1)/(\Ncal{k}+1)=r_{\rm cc}$.
Together with the upper bound above, this proves \eqref{eq:simplex}.
Whenever CC selects, $\rrob(\what)\le r_{\rm cc}\le aR_{\rm prop}/m$,
so exact \RCS{} selects the same proposals.

If $r_{\rm cc}<1$, every non-target class $\ell\ne k$ satisfies
$\Bcal{\ell}/\Ncal{\ell}<(\Bcal{\ell}+1)/(\Ncal{\ell}+1)
\le r_{\rm cc}$. Target classes contribute zero to the numerator.
Thus $r(\bv,k)=r_{\rm cc}$ exactly when $k\in\mathcal K_{\max}$
and $\bv=\bm e_k$. If $r_{\rm cc}=1$, then $B'_\ell=N'_\ell$
exactly for $\ell\in\mathcal K_{\max}$, regardless of $k$.
The average is therefore one exactly on the face spanned by
their vertices.

Hence $f(\bv)=\max_{k\in\Kzero}r(\bv,k)$ equals $r_{\rm cc}$
precisely on $\mathcal E_{\rm cc}$. By continuity of $f$ on
$\Del$ and compactness of $\overline{\mathcal U}$,
$\rrob(\mathcal U)=\max_{\bv\in\overline{\mathcal U}}f(\bv)$.
This maximum is strictly below $r_{\rm cc}$ if and only if
$\overline{\mathcal U}\cap\mathcal E_{\rm cc}=\varnothing$.
\end{proof}

When every class appears in calibration, continuity gives
$\rrob(\mathcal U)=\rrob(\overline{\mathcal U})$ for any nonempty
$\mathcal U\subseteq\Del$. If $r_{\rm cc}<1$, a sequence in
$\mathcal U$ converging to a maximizing vertex suffices for
equality with CC. If $r_{\rm cc}=1$ and $k,\ell$ are distinct maximizing
classes, even $\mathcal U=\{(\bm e_k+\bm e_\ell)/2\}$ gives
$\rrob(\mathcal U)=1$ without containing a vertex.

\subsection{\texorpdfstring{\Cref{prop:precision}}{Proposition 2} (Activity, FDR and yield)}
\label{app:proof-precision}

\begin{proof}
Conditional on $\calD$, the proposal indicators are independent
Bernoulli variables with success probability $s$. Thus
$R_{\rm prop}\sim\operatorname{Bin}(m,s)$. Since $L\ge1$, the
selection is nonempty exactly when $R_{\rm prop}\ge L$, giving
the activity in \eqref{eq:tails}.

Let $V_{\rm prop}=\sum_{j=1}^m A_j(1-Z_j)$ count proposed
non-targets. Given $\calD$, the pairs $(A_j,Z_j)$ are i.i.d.\ and
independent of $L$. Conditional on $\calD$, the proposal indicators
and $L$, the proposed candidates therefore have independent
non-target indicators with success probability $s_0/s$. This gives
\[
 V_{\rm prop}\mid R_{\rm prop}=k,L,\calD
 \sim\operatorname{Bin}(k,s_0/s).
\]
The gate keeps all $k$ proposals if $k\ge L$ and sets the FDP
to zero otherwise. Hence
\[
 \E_\lambda[\FDP\mid R_{\rm prop},L,\calD]
 =\frac{s_0}{s}\ind\{R_{\rm prop}\ge L\}.
\]
Averaging gives $\FDR_\lambda(\calD)=(s_0/s)\operatorname{Act}(\calD)$.
Averaging only over nonempty selections gives
$\pFDR_\lambda(\calD)=s_0/s$ whenever activity is positive.

By symmetry, yield is the probability that candidate~1 is a
selected target. A proposed target supplies one of the $L$
proposals needed for selection. By independence,
\[
 \yield_\lambda(\calD)
 =\Prb_\lambda\!\left(Z_1=1,A_1=1,\sum_{j=2}^m A_j\ge L-1
                   \,\middle|\,\calD\right)
 =(s-s_0)\Prb(B_{m-1}\ge L-1\mid\calD).
\]
On the same batch, take $B_{m-1}=\sum_{j=2}^m A_j$ and
$B_m=B_{m-1}+A_1$. Since $A_1\le1$, $B_m\ge L$ implies
$B_{m-1}\ge L-1$. The probability multiplying $s-s_0$ is
therefore between $\operatorname{Act}(\calD)$ and one.

Finally, all compatible mixtures give the same test cell
probabilities $\bmu$ and hence the same $s$. Given $\calD$,
the \RCS{} cutoff depends only on source calibration data and
independent random draws. Its distribution is therefore also
common to these mixtures, as is activity.
\end{proof}

\subsection{\texorpdfstring{\Cref{prop:limit}}{Proposition 3} (Gate activity with a known weight region)}
\label{app:proof-limit}

\begin{proof}
For a fixed rule, the strong law gives $R_{\rm prop}/m\to s$
almost surely. Since $s>0$, eventually there is at least one
proposal. The same law applied to the calibration sample gives
\[
 \frac{\Ncal{k}}n\longrightarrow\pi_k,\qquad
 \frac{\Bcal{k}}n\longrightarrow\pi_k\rho_k\ind\{k\in\Kzero\}
 \qquad(k=1,\ldots,K).
\]
For each compatible mixture take $w_k=\lambda_k/\pi_k$. The ratio
in \eqref{eq:ratio} is invariant to a common scale, so we may
work with these unnormalized weights. Dividing by $n$ gives
\[
 r(\bw,k)
 =\frac{(\Bcalvec/n)^\top\bw+w_k/n}
        {(\Ncalvec/n)^\top\bw+w_k/n}
 \longrightarrow
 \frac{\sum_{\ell\in\Kzero}\lambda_\ell\rho_\ell}
      {\sum_\ell\lambda_\ell}
 =s_0(\blambda).
\]
There are finitely many classes and $0\le w_\ell\le1/\pi_\ell$.
Thus the numerator and denominator converge uniformly over $\bw\in\Om_{\rm raw}$
and $k\in\Kzero$, with the denominator tending to one. Maximizing
gives $\rrob\to s_0^{\max}$ almost surely. When the limits differ,
their order eventually determines the gate decision. Bounded
convergence gives the claimed probabilities.
\end{proof}

\textbf{Equality at the boundary.}
If $s_0^{\max}=\alpha s$, the two limits alone do not determine
activity. For example, suppose $\Lambda=\{\bpi\}$, the non-target
proportion is $\alpha$ and we propose everyone. All weights equal
one, $R_{\rm prop}=m$, and the number of calibration non-targets
is $B\sim\operatorname{Bin}(n,\alpha)$. The candidate adds one
to both counts. Hence
\[
 \Prb(G=1)
 =\Prb\!\left(\frac{B+1}{n+1}\le\alpha\right)
 =\Prb\!\left(\frac{B-n\alpha}{\sqrt{n\alpha(1-\alpha)}}
       \le-\sqrt{\frac{1-\alpha}{n\alpha}}\right)
 \longrightarrow\Phi(0)=\frac12 .
\]
The cutoff for $B$ is $1-\alpha$ below its mean, a fixed difference
in units of counts. In standard deviation units the difference
vanishes, and the central limit theorem gives the limit above.
Here $\Phi$ is the standard normal distribution function. At
$\alpha=0.20$, the exact probabilities for $n=200$, $1{,}000$,
$4{,}000$ and $16{,}000$ are $0.4718$, $0.4874$, $0.4937$ and
$0.4968$, respectively.

\section{Calculations for the two-cell example}\label{app:example}

\subsection{The weight region}\label{app:region-example}

The frequencies in \Cref{sec:solubility} equal the population
probabilities in \Cref{sec:baseline}. If we know these probabilities,
the high-score equation and $\sum_k\lambda_k=1$ determine the low-score
probability as well. In normalized weights the high-score equation is
\[
 0.004v_1+0.011v_2+0.450v_3=0.495(0.4v_1+0.1v_2+0.5v_3).
\]
Its solutions in $\Del$ form the blue segment in
\Cref{fig:weight-projection}. Point A corresponds to
$\blambda=(0.1,0.4,0.5)^\top$, $\bw=(1/4,4,1)^\top$ and
$\bv=(1,16,4)^\top/21$. Knowing the non-target prevalence is
$0.5$ would single out A. Here we treat that prevalence as unknown.

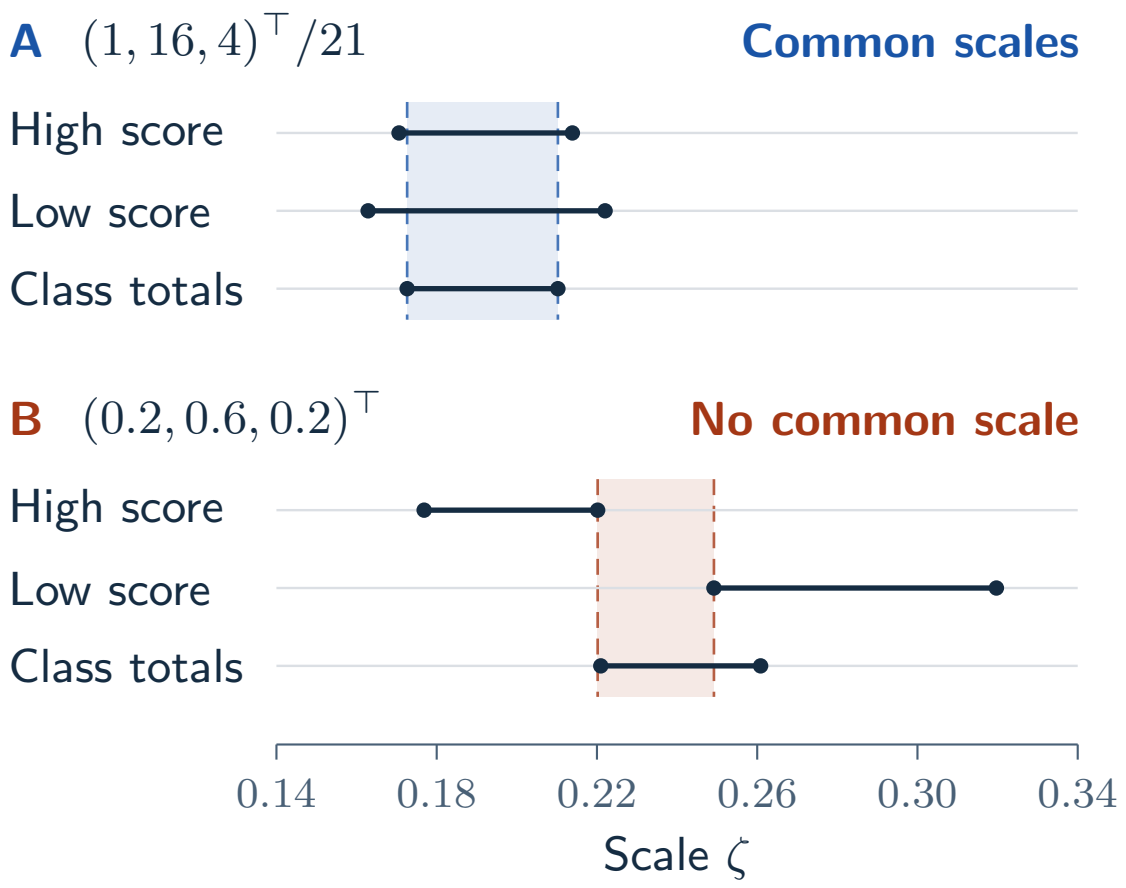
\begin{figure}[!htb]
\centering
\begin{minipage}[c]{0.49\linewidth}
\centering
\begin{tikzpicture}[x=1cm,y=1cm,
 every node/.style={font=\sffamily\footnotesize,text=ink,inner sep=0pt},
 title/.style={font=\sffamily\small\bfseries,text=ink},
 tag/.style={font=\sffamily\footnotesize\bfseries},
 tick/.style={font=\sffamily\scriptsize,text=subtle}]
\newcommand{\intervalrow}[4]{%
  \node[anchor=west] at (8.20,#2) {#1};
  \draw[subtle!20,line width=.45pt] (9.98,#2)--(15.28,#2);
  \draw[ink,line width=1pt] (#3,#2)--(#4,#2);
  \fill[ink] (#3,#2) circle (1.45pt) (#4,#2) circle (1.45pt);}
\node[tag,text=ocean,anchor=west] at (8.20,5.64) {A};
\node[anchor=west] at (8.68,5.64) {$(1,16,4)^\top/21$};
\node[tag,text=ocean,anchor=east] at (15.30,5.64) {Common scales};
  \fill[ocean!11] (10.844523,5.230) rectangle (11.841624,3.790);
  \draw[ocean!80,densely dashed,line width=.5pt] (10.844523,5.230)--(10.844523,3.790);
  \draw[ocean!80,densely dashed,line width=.5pt] (11.841624,5.230)--(11.841624,3.790);
  \intervalrow{High score}{5.025}{10.790846}{11.937451}
  \intervalrow{Low score}{4.510}{10.586447}{12.153800}
  \intervalrow{Class totals}{3.995}{10.844523}{11.841624}
\node[tag,text=rust,anchor=west] at (8.20,3.14) {B};
\node[anchor=west] at (8.68,3.14) {$(0.2,0.6,0.2)^\top$};
\node[tag,text=rust,anchor=east] at (15.30,3.14) {No common scale};
  \fill[rust!11] (12.873760,2.735) rectangle (12.104678,1.295);
  \draw[rust!80,densely dashed,line width=.5pt] (12.873760,2.735)--(12.873760,1.295);
  \draw[rust!80,densely dashed,line width=.5pt] (12.104678,2.735)--(12.104678,1.295);
  \intervalrow{High score}{2.530}{10.956876}{12.104678}
  \intervalrow{Low score}{2.015}{12.873760}{14.742085}
  \intervalrow{Class totals}{1.500}{12.125349}{13.182553}
\draw[subtle] (9.98,.98)--(15.28,.98);
\foreach \x/\z in {9.98/0.14,11.04/0.18,12.10/0.22,13.16/0.26,14.22/0.30,15.28/0.34}{
  \draw[subtle] (\x,.98)--(\x,.88);
  \node[tick] at (\x,.66) {$\z$};}
\node at (12.63,.23) {Scale $\zeta$};
\end{tikzpicture}
\end{minipage}\hfill
\begin{minipage}[c]{0.48\linewidth}
\small
\textbf{Checking a weight vector.}
Since both $\mu_c^-$ are positive, we can solve the inequalities
in \eqref{eq:pilotregion} for the scale in each cell,
\[
 \frac{\sum_k P^-_{ck}v_k}{\mu_c^+}\le\zeta\le
 \frac{\sum_k P^+_{ck}v_k}{\mu_c^-}.
\]
Intersect these two ranges with the bounds from the class totals.
At A they overlap on $[0.1726,0.2102]$. At B the upper bound
from high scores is $0.2202$, below the lower bound $0.2492$
from low scores. No single scale satisfies both.
\end{minipage}
\caption{Scale intervals from \eqref{eq:pilotregion} for two weight vectors.
The blue band marks the common scales at A. The red band marks the gap
between the two cell intervals at B.}
\label{fig:scale-intervals}
\end{figure}

For the two pilot samples of size $5{,}000$, we use error probabilities
$0.05/12$ for each of the six source intervals and $0.05/4$ for
each of the two test intervals. The $55$ high-scoring near misses
give $[0.00724,0.01593]$ for $P_{12}$, and the $2{,}475$ high
test scores give $[0.47725,0.51276]$ for $\mu_1$.
\Cref{fig:scale-intervals} compares A with a second vector, B,
for which the two cells require incompatible scales.

\subsection{Calibrating the fixed high-score rule}\label{app:fixed-example}

For $\btheta=(1,0)^\top$, the calibration counts in
\Cref{sec:solubility} give
\[
 r(\bv,k)=\frac{4v_1+11v_2+v_k}{398v_1+102v_2+500v_3+v_k},
 \qquad k=1,2 .
\]
For each $k$, the denominator is positive. A bound $r(\bv,k)\le u$
is therefore a linear inequality in $\bv$ for fixed $u$. If it
holds at every vertex, it holds throughout $\what$. We obtain
\[
 \begin{array}{@{}c@{\qquad}cc@{}}
 (v_1,v_2,v_3)&r(\bv,1)&r(\bv,2)\\
 \midrule
 (0.45724,0,0.54276)&0.00504&0.00403\\
 (0.56256,0,0.43744)&0.00635&0.00508\\
 (0,0.78736,0.21264)&0.04641&0.05041\\
 (0,0.88689,0.11311)&0.06636&\mathbf{0.07196}
 \end{array}
\]
The maximum occurs at the last vertex for $k=2$. Class~2 alone attains
$r_{\rm cc}=12/103$, so $\mathcal K_{\max}=\{2\}$. Since the
largest $v_2$ in $\what$ is approximately $0.88689$, the region
excludes $\bm e_2$. This alone guarantees the strict inequality
$\rrob(\what)<r_{\rm cc}$ by \Cref{prop:classwise}.

At $\alpha=0.08$, neither \RCS{} nor CC can select with these
calibration counts. To compare their cutoffs, we keep the data and
$\btheta=(1,0)^\top$ fixed and take $\alpha=0.25$ and $\delta=0.05$.
We use the same BH level $a=4/19$ for both methods to isolate
the effect of calibration. Since $m/a=475$,
\[
 L_{\rm RCS}=\left\lceil475\,\rrob\right\rceil=35,\qquad
 L_{\rm CC}=\left\lceil475\,r_{\rm cc}\right\rceil=56 .
\]
At $49$ high scores, the BH threshold $0.10316$ lies between
$\rrob$ and $r_{\rm cc}$, so only \RCS{} selects the proposals
(\Cref{fig:gate}). If CC uses the full level $0.25$, its cutoff
is $\lceil400\,r_{\rm cc}\rceil=47$ and it too selects all $49$.

\begingroup
\setlength{\intextsep}{5pt}
\setlength{\abovecaptionskip}{3pt}
\setlength{\belowcaptionskip}{2pt}
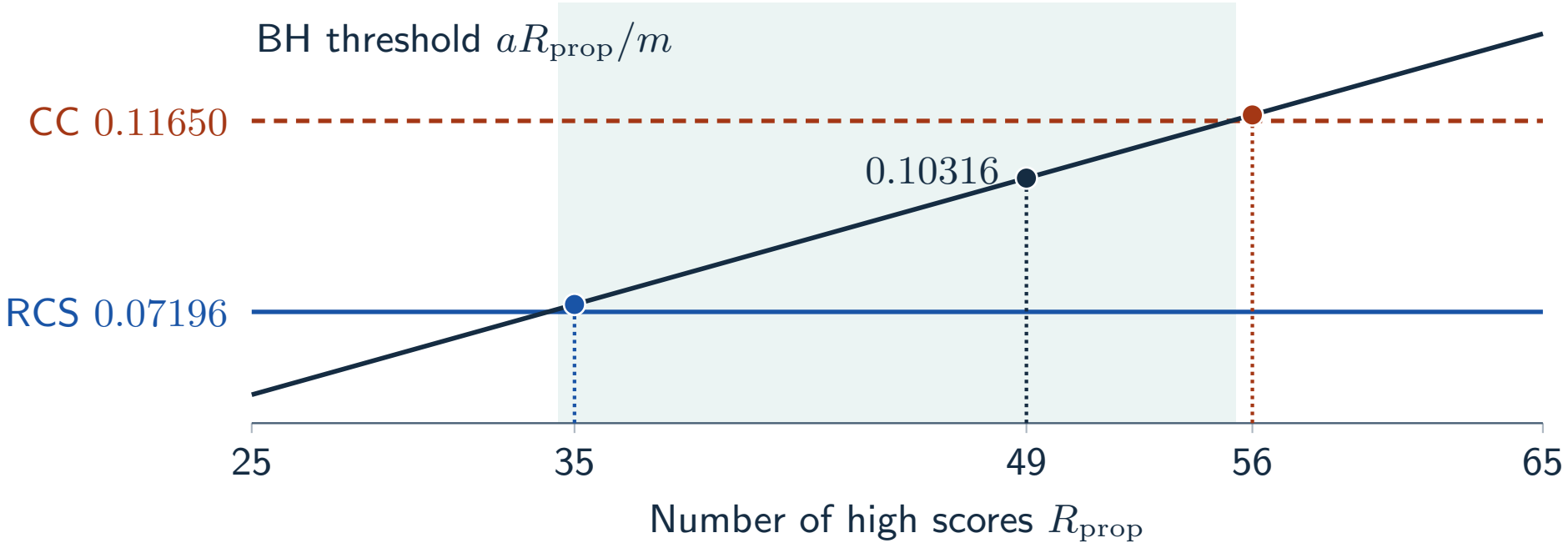
\begin{figure}[H]
\centering
\begin{tikzpicture}[x=.256cm,y=.034cm,font=\sffamily\footnotesize]
 \fill[teal!8] (34.5,46) rectangle (55.5,144);
 \foreach \x in {25,35,49,56,65}{
  \draw[subtle!45,line width=.4pt] (\x,46)--(\x,43.7);
  \node[anchor=north,text=ink] at (\x,44) {\x};}
 \draw[subtle,line width=.45pt] (25,46)--(65,46);
 \node[anchor=north,text=ink] at (45,31) {Number of high scores $R_{\rm prop}$};
 \draw[ocean,line width=1pt] (25,71.956095)--(65,71.956095);
 \draw[rust,densely dashed,line width=1pt] (25,116.504854)--(65,116.504854);
 \node[anchor=east,text=ocean] at (24.8,71.956095) {RCS $0.07196$};
 \node[anchor=east,text=rust] at (24.8,116.504854) {CC $0.11650$};
 \draw[ink,line width=1.05pt] (25,52.631579)--(65,136.842105);
 \node[anchor=west,text=ink] at (24.6,135) {BH threshold $aR_{\rm prop}/m$};
 \foreach \x/\y/\col in {35/73.684211/ocean,49/103.157895/ink,56/117.894737/rust}{
  \draw[\col,densely dotted,line width=.8pt] (\x,46)--(\x,\y);
  \filldraw[fill=\col,draw=white,line width=.5pt] (\x,\y) circle (2.4pt);}
 \node[anchor=east,text=ink] at (48.7,105) {$0.10316$};
\end{tikzpicture}
\caption{With $\alpha=0.25$ and $\delta=0.05$, both methods use the
same BH level $a=4/19$ in this comparison. For $35$ to $55$ high
scores (shaded), \RCS{} selects all proposals and CC selects none.}
\label{fig:gate}
\end{figure}
\endgroup

\subsection{How the cutoff affects activity and yield}\label{app:example-cost}

At point A, $\blambda=(0.1,0.4,0.5)^\top$, $s=0.495$ and
$s_0=0.1(0.01)+0.4(0.11)=0.045$. Fix the pilot samples and
calibration counts in \Cref{sec:solubility}. Given any positive
proposal count, the expected non-target fraction is $s_0/s=1/11$.
For $B_i\sim\operatorname{Bin}(i,s)$ and $1\le L\le100$,
\eqref{eq:tails} gives
\[
 \pFDR_\lambda(\calD,L)=\frac{1}{11},\qquad
 \FDR_\lambda(\calD,L)=\frac{1}{11}\Prb(B_{100}\ge L).
\]
A batch contains $100(s-s_0)=45$ proposed targets on average.
Each counts toward the cutoff, so its selection requires at least
$L-1$ other proposals. Hence
$\E_\lambda[T\mid\calD,L]=45\,\Prb(B_{99}\ge L-1)$.

\begingroup
\setlength{\intextsep}{5pt}
\setlength{\abovecaptionskip}{3pt}
\setlength{\belowcaptionskip}{3pt}
\begin{table}[H]
\centering\small
\caption{Performance at point A for the fixed high-score rule,
conditional on the calibration counts in \Cref{sec:solubility}.
\RCS{} and CC both use $a=4/19$.}
\label{tab:cutoff-comparison}
\begin{tabular*}{\linewidth}{@{\extracolsep{\fill}}lccc@{}}
\toprule
Measure & Select every proposal & \RCS{} & CC\\
\midrule
Cutoff $L$ & $1$ & $35$ & $56$\\
Activity & $1-(1-s)^{100}\simeq1$ & $0.99875$ & $0.11500$\\
FDR & $0.09091$ & $0.09080$ & $0.01045$\\
pFDR & $0.09091$ & $0.09091$ & $0.09091$\\
Expected targets selected per batch & $45.00$ & $44.96$ & $6.06$\\
\bottomrule
\end{tabular*}
\end{table}
\endgroup

At $a=4/19$, CC selects in $11.50\%$ of batches and \RCS{} in
$99.88\%$ (\Cref{tab:cutoff-comparison}). This difference explains
the lower FDR of CC. Both have the same pFDR, but \RCS{} selects
about $39$ more targets per batch for this calibration sample.

\subsection{Gate activity as the low-score proposal probability changes}
\label{app:limit-example}

With known $\bP,\bmu$, set $\delta=0$, $a=\alpha=0.25$ and $\theta_1=1$.
Every compatible mixture gives $s=0.495+0.505\theta_2$ and
$s_0=s-\lambda_3(0.90+0.10\theta_2)$. Setting $\lambda_2=0$ or
$\lambda_1=0$ in $0.01\lambda_1+0.11\lambda_2+0.90\lambda_3=0.495$
with $\sum_k\lambda_k=1$ gives the two endpoint mixtures
$(81,0,97)^\top/178$ and $(0,81,77)^\top/158$. Their normalized
importance weights are the endpoints of the blue segment in
\Cref{fig:weight-projection}. The second mixture has the smaller
target proportion, so
\[
 \rrob\longrightarrow s_0^{\max}
 =\frac{81}{158}(0.11+0.89\theta_2),\qquad
 \frac{\alpha R_{\rm prop}}{m}\longrightarrow 0.25(0.495+0.505\theta_2).
\]
The two limits coincide at $\theta_2=4257/20857\simeq0.2041$.
Below this value the gate opens with probability tending to one.
Above it the gate closes with probability tending to one.

\begingroup
\setlength{\intextsep}{5pt}
\setlength{\abovecaptionskip}{3pt}
\setlength{\belowcaptionskip}{3pt}
\begin{table}[H]
\centering\small
\caption{Limiting gate activity with $\theta_1=1$, known $\bP,\bmu$
and $\alpha=0.25$. The last column follows from \Cref{prop:limit}.}
\label{tab:limit-activity}
\begin{tabular*}{\linewidth}{@{\extracolsep{\fill}}lccccc@{}}
\toprule
$\theta_2$ & $s$ & $s_0^{\max}$ & $\alpha s$ & $s_0^{\max}/s$ & $\lim_{n,m\to\infty}\Prb(G=1)$\\
\midrule
$0.00000$ & $0.49500$ & $0.05639$ & $0.12375$ & $0.11392$ & $1$\\
$0.20000$ & $0.59600$ & $0.14765$ & $0.14900$ & $0.24773$ & $1$\\
$0.22000$ & $0.60610$ & $0.15677$ & $0.15153$ & $0.25866$ & $0$\\
$0.25000$ & $0.62125$ & $0.17046$ & $0.15531$ & $0.27438$ & $0$\\
\bottomrule
\end{tabular*}
\end{table}
\endgroup

Raising $\theta_2$ from $0.20$ to $0.22$ takes $s_0^{\max}/s$ from
$0.24773$ to $0.25866$ (\Cref{tab:limit-activity}). The gate closes
asymptotically even at point A, where $s_0/s=0.23940$ up to rounding.

\end{document}